\documentclass[10pt,sort&compress,]{elsarticle}

\makeatletter
  \long\def\pprintMaketitle{\clearpage
  \iflongmktitle\if@twocolumn\let\columnwidth=\textwidth\fi\fi
  \resetTitleCounters
  \def\baselinestretch{1}%
  \printFirstPageNotes
  \begin{center}%
 \thispagestyle{pprintTitle}%
   \def\baselinestretch{1}%
    {\large\bf\@title}\par\vskip5pt
    \normalsize\elsauthors\par\vskip5pt
    \footnotesize\itshape\elsaddress\par\vskip10pt
    \end{center}%
  \gdef\thefootnote{\arabic{footnote}}%
  }
\makeatother

\newcommand\blfootnote[1]{%
  \begingroup
  \renewcommand\thefootnote{}\footnote{#1}%
  \addtocounter{footnote}{-1}%
  \endgroup
}

\usepackage[T1]{fontenc}
\usepackage{abstract}
\usepackage[margin=1in]{geometry}
\usepackage{amsmath,amssymb,amsthm}
\usepackage{mathtools}

\usepackage{bm}
\usepackage{booktabs}
\usepackage{listings}
\usepackage{xcolor}
\usepackage{stmaryrd}
\SetSymbolFont{stmry}{bold}{U}{stmry}{m}{n}
\usepackage{graphicx}
\usepackage{float}
\usepackage{etoolbox}
\usepackage{array}
\usepackage[parfill]{parskip}
\usepackage{lineno}

\usepackage[labelfont=bf,font=footnotesize]{caption}

\usepackage[subrefformat=parens,labelformat=parens,labelsep=space,labelfont=small,font=small]{subcaption}
\makeatletter
\def\stdalph#1{\ifcase#1\or a\or b\or c\or d\or e\or f\or g\or h\or i\or j\or
  k\or l\or m\or n\or o\or p\or q\or r\or s\or t\or u\or v\or w\or x\or y\or z\fi}
\makeatother

\usepackage{microtype}
\usepackage{textcomp}

\AtBeginEnvironment{tabular}{\footnotesize}

\usepackage{siunitx}
\DeclareSIUnit{\flops}{FLOPs}
\DeclareSIUnit{\tflops}{TFLOPS}
\DeclareSIUnit{\pflops}{PFLOPS}
\DeclareSIUnit{\flopsperbyte}{FLOPs/byte}
\DeclareSIUnit{\pspergp}{ps/gridpoint}

\graphicspath{ {./figs/} }

\usepackage{tikz}
\usetikzlibrary{shapes.geometric}

\definecolor{lightblue}{rgb}{0.63, 0.74, 0.78}
\definecolor{seagreen}{rgb}{0.18, 0.42, 0.41}
\definecolor{orange}{rgb}{0.85, 0.55, 0.13}
\definecolor{silver}{rgb}{0.69, 0.67, 0.66}
\definecolor{rust}{rgb}{0.72, 0.26, 0.06}
\definecolor{purp}{RGB}{68, 14, 156}

\colorlet{lightrust}{rust!50!white}
\colorlet{lightorange}{orange!25!white}
\colorlet{lightlightblue}{lightblue}
\colorlet{lightsilver}{silver!30!white}
\colorlet{darkorange}{orange!75!black}
\colorlet{darksilver}{silver!65!black}
\colorlet{darklightblue}{lightblue!65!black}
\colorlet{darkrust}{rust!85!black}
\colorlet{darkseagreen}{seagreen!85!black}

\definecolor{RYB1}{rgb}{0.72, 0.26, 0.06}
\definecolor{RYB2}{rgb}{0.18, 0.42, 0.41}
\definecolor{RYB3}{rgb}{0.63, 0.74, 0.78}
\definecolor{RYB4}{RGB}{251,220,127}
\definecolor{RYB5}{rgb}{0.69, 0.67, 0.66}
\definecolor{RYB6}{rgb}{0.85, 0.55, 0.13}
\definecolor{RYB7}{RGB}{128, 177, 211}

\colorlet{cFP8}{darkrust}
\colorlet{cFP32}{darkorange}
\colorlet{cBF16}{orange}
\colorlet{cFP16}{darkseagreen}

\colorlet{cFP64}{purp}

\colorlet{cBaseThomas}{black!50}
\colorlet{cBaseThomasLight}{black!90}
\colorlet{cBaseThomasFaint}{black!30}
\colorlet{cBaseCompack}{black!50}
\colorlet{cBaseCompackLight}{black!90}
\colorlet{cBaseSparse}{black!30}

\colorlet{cTF32roof}{cBaseThomas}

\colorlet{cTCFP8}{cFP8}
\colorlet{cTCFP16}{cFP16}
\colorlet{cTCBF16}{cBF16}
\colorlet{cTCTF32}{cTF32roof}

\colorlet{cThomasTri}{silver}
\colorlet{cThomasPnt}{orange}
\colorlet{cGEMM}{seagreen}
\colorlet{cTF32}{purp}

\colorlet{cFadeLabel}{black!60}
\colorlet{cFadeLabelLight}{black!45}

\definecolor{cPrecFP64}{HTML}{1A1A1A}
\definecolor{cPrecFP32}{HTML}{440E9C}
\definecolor{cPrecTF32}{HTML}{2D6B68}
\definecolor{cPrecFP16}{HTML}{B7420F}

\definecolor{cN64} {HTML}{AABFD4}
\definecolor{cN128}{HTML}{5588BB}
\definecolor{cN256}{HTML}{1A4A80}
\definecolor{cN512}{HTML}{0A1F3A}

\tikzset{
  mk circle/.style   = {mark=*,         mark size=3.3pt},
  mk square/.style   = {mark=square*,   mark size=3.1pt},
  mk triangle/.style = {mark=triangle*, mark size=4pt},
  mk diamond/.style  = {mark=diamond*,  mark size=3.7pt},
  mk pentagon/.style = {mark=pentagon*, mark size=3.6pt},
  mk star/.style     = {mark=star,      mark size=3.7pt},
}

\usepackage{algorithm}
\usepackage{algpseudocode}
\algrenewcommand\algorithmicrequire{\textbf{Input:}}
\algrenewcommand\algorithmicensure{\textbf{Output:}}

\usepackage{hyperref}
\hypersetup{
  colorlinks=true,
}

\usepackage[nameinlink]{cleveref}
\crefname{lstlisting}{listing}{listings}
\Crefname{lstlisting}{Listing}{Listings}
\crefname{equation}{}{}

\newcommand{\ve}[1]{\bm{#1}}
\newcommand{\bff}{\ve{f}}
\newcommand{\br}{\ve{r}}
\newcommand{\bT}{\ve{T}}
\newcommand{\Tinv}{{\bT^{-1}}}
\newcommand{\bR}{\ve{R}}
\newcommand{\bD}{\ve{D}}
\newcommand{\bU}{\ve{U}}
\newcommand{\bM}{\ve{M}}
\newcommand{\bF}{\ve{F}}
\newcommand{\bS}{\ve{S}}
\newcommand{\bG}{\ve{G}}
\newcommand{\bP}{\ve{P}}
\newcommand{\xcompact}{x3d2}
\newcommand{\compack}{Compack3D}

\newcommand{\sx}{\times}
\newcommand{\Rey}{\mbox{\textrm{Re}}}
\newcommand{\Ma}{\mbox{\textrm{Ma}}}

\journal{}

\begin{document}

\hypersetup{
  linkcolor=darkrust,
  citecolor=seagreen,
  urlcolor=darkrust,
  pdfauthor={Spencer H. Bryngelson},
}

\begin{frontmatter}

\title{\large\bfseries Turning Compact Finite Differences into Tensor-Core Matrix Products}

\author{Spencer~H.~Bryngelson}

\address{Walker Department of Mechanical Engineering, The University of Texas at Austin, Austin, TX 78712, USA\vspace{-0.35cm}}
\address{Oden Institute for Computational Engineering and Sciences, The University of Texas at Austin, Austin, TX 78712, USA}

\date{}

\end{frontmatter}

\blfootnote{
\noindent Corresponding author: Spencer~H.~Bryngelson, \url{shb@utexas.edu}.
The code is available at \url{https://github.com/sbryngelson/tensor-core-finite-diff}.}

\vspace{-4ex}
\begin{abstract}
High-order compact finite-difference schemes require implicit banded-line solves.
We replace each constant-in-time line solve by a tensor-core GEMM with the precomputed inverse of the banded operator.
The same GEMM handles tridiagonal and pentadiagonal schemes, non-periodic boundaries and stretched grids.
The GEMM does more arithmetic than a Thomas solve but moves less data: hardware counters show Thomas solves moving 19 to 25 bytes per grid point in FP16, versus 4 to 5.3 for the GEMM and a compulsory 4.
A Thomas solver moving only this compulsory traffic at full bandwidth would be faster above 370 to 580 points per direction.
In IEEE FP32 the GEMM is slower than a tuned Thomas solver; in FP16 at 1024 points per direction, isolated solves run up to 12 times faster than published GPU baselines and 4 to 5 times faster than vendor tridiagonal solvers on H200 and MI350X.
For a compressible Navier--Stokes right-hand side on this grid, FP16 GEMMs with FP32 state are 8 to 15 times faster than a Thomas-based code on H200 and B200, and the H200 solves alone are 5.5 times faster.
With an FP32 Pad\'e solution filter after every Runge--Kutta stage, TF32 and FP16 GEMMs with FP32 state stay within 0.07\% of FP32 in kinetic energy and 0.11\% in dissipation for the Taylor--Green vortex from Mach 0.1 to 1.25, whereas FP16 state diverges.
Including the filter, an FP16 time step on H200 is 2.4 times faster than a Thomas step at 512 points per direction and 1.7 times at 1024.
\end{abstract}


\section{Introduction}

High-order compact finite-difference (FD) schemes~\cite{lele1992,kennedy1994} are widely used in direct numerical simulation (DNS) and large-eddy simulation (LES) of fluid flows~\cite{pirozzoli2011,wang2013}.
Compact FD schemes provide spectral-like resolution on structured grids.
Since they implicitly couple the derivative values at neighboring grid points, they have high accuracy without the wide explicit stencils otherwise required.
These schemes are designed for flows without shocks or other discontinuities.
Flows with shocks instead use ENO/WENO reconstruction~\cite{shu1988,shu1997} or augment the compact stencil with localized artificial diffusivity (LAD)~\cite{cook2004,cook2005,kawailele2008}.
As large-scale DNS and LES move to GPU-based systems, evaluating compact-FD operators efficiently on these architectures has become a central challenge.

The computational bottleneck is the implicit line solve~\cite{tutkun2012,song2022,akkurt2025,zhang2010,laszlo2016}.
DNS and LES codes using compact FD work on structured three-dimensional grids with $N$ points per dimension; a compact-FD derivative along each grid line is obtained by solving the $N \times N$ banded linear system $\bT \bff' = \br$, where the left-hand side (LHS) matrix $\bT$ couples neighboring derivative values and the right-hand side (RHS) $\br$ is assembled from the function values via a stencil.
The standard solver, Thomas elimination~\cite{thomas1949}, has an $O(N)$ sequential dependency chain that eliminates GPU parallelism within each line.
For a 3D problem, one full compact-FD sweep comprises $5 \times 3 \times N^2$ independent lines ($5$ conserved variables, $3$ sweep directions, $N^2$ lines per direction), each an $N$-step sequential solve.
The solve is memory-bound, yet the implementations we measured move the data a solve requires at less than a tenth of peak memory bandwidth (\cref{sec:datavolume}).
Parallel cyclic reduction (PCR) reduces the sequential depth to $O(\log N)$ but introduces global-barrier synchronization that, at the $N$ values we test, more than offsets this gain.
The two principal published GPU compact-FD codebases, \xcompact{}~\cite{akkurt2025} (the GPU-native successor to XCompact3d~\cite{bartholomew2020}) and \compack{}~\cite{song2022,song2024}, both remain memory-bandwidth-bound.

\begin{figure}[tbph]
  \centering
  \includegraphics{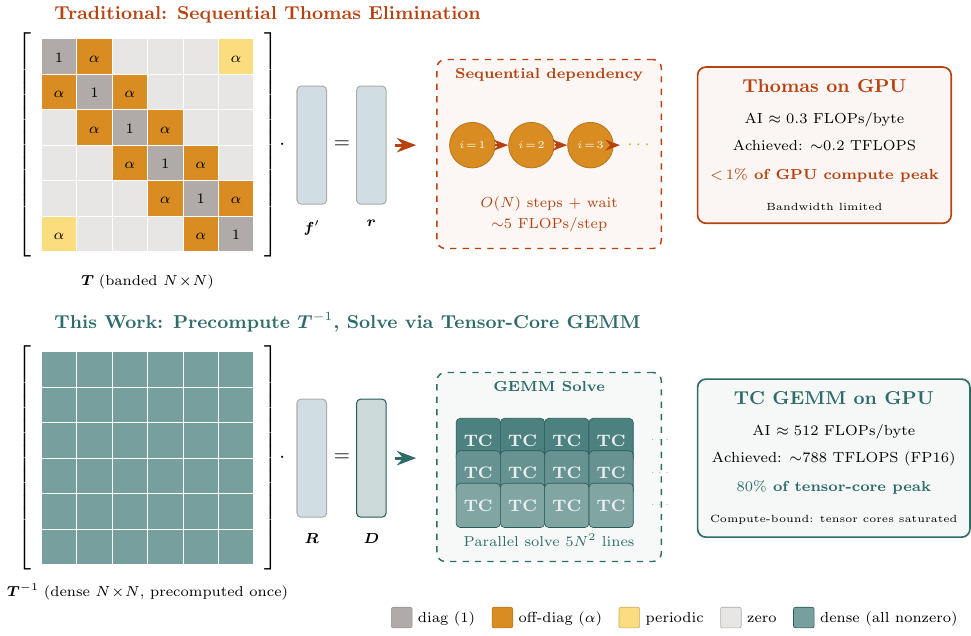}
  \caption{
    Replacing a sequential banded solve (Thomas algorithm, $O(N)$ dependency chain per line) with a dense GEMM against a precomputed $\Tinv$.
    $\bff'$ and $\br$ are the derivative and RHS vectors for a single line; $\bR$ ($5N^2 \times N$) stacks all RHS vectors for one sweep direction; $\bD$ ($5N^2 \times N$) is the corresponding output.}
  \label{fig:schematic}
\end{figure}

We use a structural property of compact-FD operators that is known~\cite{golub2013} but underutilized in the GPU context.
For a fixed uniform or mapped grid, $\bT$ is constant in time, so its dense inverse $\Tinv$ can be precomputed once at startup and reused at every time step.
This reformulates the compact-FD line solve as a dense matrix--matrix product, executed as a tensor-core (TC) GEMM (general matrix--matrix multiply) via vendor libraries.
If every executed operation is counted, the GEMM is compute-bound on the roofline~\cite{williams2009}.
It performs $2N/5$ times more arithmetic than the Thomas algorithm and still runs faster.
The Thomas kernels we profiled on MI350X and H200 move several times the compulsory traffic of a solve, while the GEMM moves little more than that (\cref{sec:datavolume}).
The GEMM form can also run in the reduced-precision tensor-core formats (TF32, FP16, FP8).
Tensor cores accelerate only dense matrix products of high arithmetic intensity~\cite{markidis2018}, so a banded solver running in lower precision gains only from the smaller data volume~\cite{williams2009}.
The overall strategy is shown in \cref{fig:schematic}.

For explicit stencils, reformulation as a tensor-core GEMM has been studied previously.
\citet{liu2022} first adapted the tensor-core unit to explicit stencil sweeps; subsequent work explores matrix-lowering of the stencil neighborhood (im2col-style)~\cite{chen2024}, low-rank decomposition~\cite{zhang2024}, and FFT-based bridges~\cite{han2025}, with PDE-targeted variants in~\citet{fevre2024}.
The implicit compact-FD line solve admits no direct stencil representation, so these techniques do not apply; the dense-inverse reformulation used here is the implicit-operator analog of the same idea.

\citet{tutkun2012} first implemented GPU-accelerated compact finite differences using Thomas and PCR (parallel cyclic reduction) solvers.
More recent codebases continue along the same trajectory: \xcompact{}~\cite{akkurt2025} uses a distributed Thomas algorithm with partial-differential substitution, and \compack{}~\cite{song2022,song2024} uses PCR, among other solvers.
These solvers each target a single band size, tridiagonal for \xcompact{} and pentadiagonal for \compack{}, with band size controlling, in part, the achieved order of accuracy.
Both solvers are highly optimized for NVIDIA GPUs.
The dense-GEMM reformulation handles tridiagonal and pentadiagonal operators at identical GEMM cost, since $\Tinv$ is $N \times N$ regardless of band size, and provides a single unified code path via the same call to an optimized vendor library.

The observation that a precomputed dense product can replace a banded solve is classical.
For circulant systems, it underlies, for example, FFT-based direct solvers~\cite{swarztrauber1977}.
Here, we show that this reformulation lets compact-FD solves run on tensor cores.
Once the solve is cast as a GEMM with an arithmetic intensity (AI) of approximately \qty{500}{\flopsperbyte} (counting all executed operations), it can use the precision tiers, kernel-selection heuristics, and tuned kernels of vendor dense linear algebra libraries.

Precision below FP64 (8-byte reals) is unconventional for CFD computation or storage, but it has theoretical and practical support.
Theory centers primarily on dense LU factorization with iterative refinement~\cite{blanchard2020,carson2018,haidar2018,higham2022}.
These works establish the conditions under which a low-precision solve followed by a high-precision correction recovers full accuracy, and characterize the cost trade-off against residual-evaluation overhead.
Compact FD lends itself to a simpler analysis of the differencing operator.
The compact-FD operator is well-conditioned even for the 10th-order pentadiagonal scheme, independent of $N$ (shown in \cref{sec:precision}).
The rounding error of a reduced-precision solve therefore stays near a fixed relative level of ${\sim}10^{-3}$ for FP16 or TF32 operands under grid refinement.
Since this level exceeds the truncation error of well-resolved modes, we evaluate its effect on the flow statistics (\cref{sec:e2e_accuracy}).

Prior work reports that turbulent flow simulations tolerate reduced floating-point precision in many configurations, with operator-specific exceptions (\cref{sec:limitations}): pseudo-spectral DNS of homogeneous turbulence~\cite{homann2007}, explicit finite-difference Navier--Stokes~\cite{siklossi2025}, scale-resolving simulations spanning multiple incompressible and compressible solvers and canonical turbulent benchmarks~\cite{karp2025}, high-order implicit LES of Taylor--Green, cylinder, turbine-cascade, and deep-stall airfoil cases~\cite{witherden2020}, GPU-accelerated high-order unsteady simulations~\cite{vermeire2017}, hybrid-precision finite-volume compressible flow on unstructured grids~\cite{wang2025}, and general-purpose finite-volume CFD covering incompressible, compressible, multiphase, and shock-containing flows~\cite{brogi2024}.
Lattice Boltzmann simulations behave similarly with 16-bit storage formats~\cite{lehmann2022}.
Weather and climate modeling has the longest record of such work, from single-precision operational forecasts~\cite{vana2017} and mixed-precision ocean models~\cite{tintoprims2019} to 16-bit arithmetic~\cite{klower2020} and stochastic rounding~\cite{paxton2022}.
\citet{croci2022} review stochastic rounding and \citet{connolly2021} analyze its error.
These studies are part of a broader mixed-precision numerical-linear-algebra effort surveyed by~\citet{abdelfattah2021}.
\citet{kashi2026} survey its use across scientific applications.
This evidence suggests that the per-step rounding of FP16 or TF32 GEMMs need not accumulate to levels that affect the resolved flow.
\Cref{sec:e2e_accuracy} tests this for the present method.
Where every solve must match FP32, iterative refinement recovers that accuracy at the cost given in \cref{sec:precision_recovery}.

To our knowledge, dense-inverse reformulations of banded solves~\cite{swarztrauber1977,buzbee1970} have not been applied to the tensor cores or matrix units of modern NVIDIA and AMD accelerators, nor combined with reduced-precision formats spanning FP32 to FP8.
The closest precedent computes the Legendre transforms of a spectral weather model on tensor cores~\cite{hatfield2019}, but those transforms are dense matrix products to begin with.
GEMM-reformulated compact finite-difference operators have also not been deployed in full PDE simulations.
We deploy the reformulation in an end-to-end compressible DNS step and, for the configurations validated there, build complete time steps from the measured right-hand-side and filter costs, including the compact Pad\'e solution filter~\cite{visbal2002}.

The paper proceeds with \cref{sec:reformulation}, which states the dense reformulation, its structural properties, and where it applies.
\Cref{sec:impl} describes the implementation: tensor-core dispatch with the fused state update, and the fused Pad\'e-filter operator.
\Cref{sec:precision} analyzes conditioning and forward error, and the cost of iterative refinement.
\Cref{sec:setup} describes the hardware, test cases, and baselines, and \cref{sec:perfmodel} compares the arithmetic and DRAM traffic of the GEMM and Thomas solvers.
\Cref{sec:results} reports isolated-solve benchmarks on NVIDIA H200 and B200 and AMD MI300A and MI350X.
\Cref{sec:e2e} applies the method to a full compressible Navier--Stokes solver and tests its accuracy and multi-GPU scaling.
\Cref{sec:limitations} discusses limitations and \cref{sec:conclusions} summarizes findings.
Appendices give the benchmark equations (\cref{sec:equations}) and the isentropic-vortex precision study (\cref{sec:vortex_precision}).

\section{Reformulation of compact finite-difference operators}
\label{sec:reformulation}

\begin{table}[tbph]
  \centering
  \caption{
    Notation used throughout the paper.
    The batch size $B = 5N^2$ counts $N^2$ spatial lines per direction, each with 5 conserved variables, for an $N^3$ grid.
  }
  \label{tab:notation}
  \begin{tabular}{rll}
    \toprule
    Symbol & Shape & Definition \\
    \midrule
    $N$ & scalar & grid size per dimension (and per compact-FD line) \\
    $\bff,\ \bff'$ & $N$ & line values and their compact-FD derivative \\
    $\br = \bS\bff$ & $N$ & explicit RHS vector for one line \\
    $B$ & scalar & batch size ($= 5N^2$ lines per sweep direction) \\
    $P$ & scalar & number of MPI ranks \\
    $\bT$ & $N \times N$ & compact-FD LHS operator (tri- or penta-diagonal) \\
    $\bS$ & $N \times N$ & compact-FD explicit RHS stencil \\
    $\bS_1,\ \bS_2$ & $N \times N$ & explicit RHS stencils for 1st and 2nd derivatives \\
    $\Tinv$ & $N \times N$ & precomputed inverse of $\bT$ \\
    $\Tinv_1,\ \Tinv_2$ & $N \times N$ & precomputed inverses for 1st and 2nd derivatives \\
    $\bF$ & $N \times N$ & Pad\'e filter LHS \\
    $\bS_f$ & $N \times N$ & Pad\'e filter RHS stencil \\
    $\bM_f = \bF^{-1} \bS_f \Tinv$ & $N \times N$ & fused derivative-and-filter operator \\
    $\bR$ & $5N^2 \times N$ & stacked RHS matrix for one sweep direction \\
    $\bD$ & $5N^2 \times N$ & stacked derivative output \\
    $\bU$ & $5 \times N^3$ & state tensor (5 state variables on 3D grid) \\
    $\alpha,\ \beta$ & scalar & compact-scheme coefficients \\
    $\varepsilon$ & scalar & floating-point rounding unit (machine epsilon) \\
    $\kappa(\, \cdot \, )$ & scalar & 2-norm condition number \\
    $\Pi$ & scalar & achieved FLOP throughput rate of a kernel \\
    $S$ & scalar & TC-GEMM speedup over Thomas (eq.~\ref{eq:speedup-model}) \\
    $n\sx$ & scalar & speedup multiplier ($n$-times faster) \\
    \texttt{X/Y} & --- & X: GEMM compute precision, Y: state storage precision \\
    \bottomrule
  \end{tabular}
\end{table}

\subsection{Compact finite-difference line solves}
\label{sec:cfd_formulation}

Compact finite-difference schemes~\cite{lele1992} achieve high formal accuracy via implicit coupling of derivative values at neighboring grid points.
For the first derivative on a uniform grid with spacing $h$, a tridiagonal scheme takes the form
\begin{equation}
  \alpha f'_{i-1} + f'_i + \alpha f'_{i+1}
  = a\,\frac{f_{i+1}-f_{i-1}}{2h} + b\,\frac{f_{i+2}-f_{i-2}}{4h},
  \label{eq:cfd_pointwise}
\end{equation}
where $f_i = f(x_i)$ is the function value at grid point $x_i$ and $f'_i$ approximates its first derivative there, and $\alpha$, $a$, $b$ are chosen to satisfy a target order of accuracy; the 6th-order Pad\'e scheme~\cite{lele1992} used in this work sets $\alpha = 1/3$, $a = 14/9$, $b = 1/9$.
Applying \cref{eq:cfd_pointwise} to all $N$ interior points and closing the boundary rows with one-sided or periodic stencils gives an $N \times N$ matrix system, with $\bff = (f_1, \ldots, f_N)^{\mathsf T}$ and $\bff' = (f'_1, \ldots, f'_N)^{\mathsf T}$,
\begin{equation}
  \bT \bff' = \bS \bff \equiv \br,
  \label{eq:cfd_system}
\end{equation}
where $\bT$ is a tridiagonal banded (or broader-banded for higher-order schemes) LHS matrix whose off-diagonal entries are the implicit coefficients $\alpha$, and $\bS$ is the banded explicit RHS stencil matrix encoding the $a$ and $b$ weights.
A line in this context is a 1D array of $N$ grid points at fixed indices in the two perpendicular directions; each line yields one instance of \cref{eq:cfd_system}.
For an $N^3$ grid, there are $N^2$ lines per coordinate direction.
A derivative pass in one direction thus solves $5N^2$ such systems, one per line for each of the five conserved variables of the compressible Navier--Stokes equations.

\subsection{Dense reformulation with precomputed \texorpdfstring{$\Tinv$}{T-inverse}}
\label{sec:reform_dense}

We take advantage of two properties of the compact-scheme LHS matrix $\bT$~\cite{lele1992}.
First, $\bT$ is constant in time for a time-invariant grid, so $\bT$ and $\Tinv$ can be computed once at startup.
\citet{carroll2021} use this property in batched-Thomas form by storing one shared LHS for the batch, but do not move to a dense inverse and so remain bandwidth-bound.
Second, $\Tinv$ is $N \times N$ regardless of scheme band size or boundary conditions.
For $N = 1024$ in FP16 (2-byte reals), $\Tinv$ occupies \qty{2}{\mega\byte}.
This storage is negligible on current data-center GPUs, since an NVIDIA H200 has \qty{141}{\giga\byte} of HBM and \qty{60}{\mega\byte} of L2 cache.

Given $\Tinv$, the compact-FD solve reduces to a single dense matrix--matrix product (GEMM).
For one direction of a 3D problem, we stack the $5 N^2$ right-hand-sides into a $5N^2 \times N$ matrix $\bR$, solving
\begin{equation}
  \bD = \bR \Tinv^{\mathsf T},
  \label{eq:gemm}
\end{equation}
which is a standard row-major GEMM of shapes $(5N^2, N) \times (N, N) \to (5N^2, N)$.
Thus, we further shift the burden of developing specialized libraries for line-batched solves to the vendor.
Vendors already ship tuned GEMM libraries for tensor and matrix cores at each precision tier, such as cuBLAS and hipBLASLt~\cite{markidis2018}, driven by demand from machine learning~\cite{jouppi2017,choquette2021,dally2021}.

\subsection{Construction and decay of \texorpdfstring{$\Tinv$}{T-inverse}}
\label{sec:tinv}

For each operator we assemble $\bT$ in FP64 and form $\Tinv$ by LU factorization with partial pivoting followed by triangular solves against the identity (LAPACK \texttt{getrf} and \texttt{getri}).
For $N=1024$ this takes \qty{24}{\milli\second} on the host CPU of one MI350X node, less than one time step at this grid size, with $\|\bT\Tinv - I\|_F = \num{4e-15}$.
When $\bT$ is circulant (periodic directions), $\Tinv$ is also circulant and follows in closed form.
Its first column is the inverse discrete Fourier transform of $1/\lambda_k$, where $\lambda_k$ are the eigenvalues of $\bT$ given in \cref{eq:T_eigenvalues}.
The resulting $O(N \log N)$ construction agrees with the LU inverse to \num{3e-16}.
We use LU throughout, since it also handles the non-periodic directions, whose boundary closures make $\bT$ non-circulant but keep it constant in time.
Stretched or curvilinear grids treated in computational coordinates~\cite{song2024} keep the uniform-grid $\bT$ and apply the metric after the GEMM (\cref{sec:scope}).

The entries of $\Tinv$ decay geometrically away from the diagonal~\cite{demko1984}.
For the sixth-order tridiagonal scheme, $|(\Tinv)_{ij}| \propto |q|^{|i-j|}$ with $q = (-1+\sqrt{1-4\alpha^2})/(2\alpha) \approx -0.382$, so entries are below $10^{-3}$ of the diagonal beyond $|i-j| = 7$.
After rounding to FP16, only 37 of the $1024$ entries in a row are nonzero.
Thus, ${\sim}\qty{96}{\percent}$ of the multiplications in the dense GEMM involve exact zeros.

\subsection{Structural properties of the dense operator}
\label{sec:structural_advantages}

Let $(M, K, N_\mathrm{col})$ denote the standard GEMM shape, where $M$ is the row count of the left operand, $K$ is the shared inner dimension, and $N_\mathrm{col}$ is the column count of the right operand and output; for the per-direction sweep of \cref{eq:gemm}, $M = 5N^2$ (the batch height) and $K = N_\mathrm{col} = N$.
For a fixed $(M, K, N_\mathrm{col})$ GEMM shape and a fixed vendor-library algorithm selection, the arithmetic and memory traffic of $\bD = \bR \, \Tinv^{\mathsf T}$ depend on the shape and element data type only, independent of the values held in $\Tinv$ and $\bR$.
For example, cuBLAS and hipBLASLt fix their algorithmic traversal and memory-access patterns based solely on shape.
The runtime can still depend on the values through power draw (\cref{sec:roofline-cmp}).
The structural advantages of dense GEMMs over banded-LHS solvers follow.

Building $\Tinv$ from a periodic or non-periodic LHS produces different numerical contents but the same $N\times N$ shape, so the GEMM cost is identical for any boundary condition: \qty{2.692}{\milli\second} (periodic) against \qty{2.693}{\milli\second} (non-periodic) on an H200 with $N = 1024$ in FP16.
This \qty{0.04}{\percent} difference in GEMM time is within timing noise.
The invariance holds for the GEMM cost, while non-periodic boundary closures change the contents of both $\bT$ and $\bS$ (\cref{tab:scope}) and need the same scheme-specific treatment as in traditional compact-FD solvers.
The same shape-invariance holds across band sizes and derivative orders: 6th-order tridiagonal and 10th-order pentadiagonal schemes produce different $\Tinv$ values but identical $N\times N$ GEMMs (\qty{2.660}{\milli\second} each for $N=1024$ in FP16), and 1st- and 2nd-derivative schemes likewise differ only in their numerical coefficients, not the GEMM shape.
By contrast, published GPU Thomas solvers are tri- or penta-diagonal-only (neglecting high-order compact-FD schemes), and PCR costs scale linearly with band size.

Production compact-FD DNS codes distribute an $N^3$ grid across $P$ MPI ranks in pencils and use all-to-all transposes to provide each rank with complete lines along the sweep direction~\cite{akkurt2025,song2022,costa2025}.
The batch-parallel GEMM fits this layout unchanged.
$\Tinv$ occupies \qty{2}{\mega\byte} for $N=1024$ in FP16, so every rank stores a copy.
Each sweep is a local GEMM of shape $(5 N_\mathrm{loc}^2, N) \times (N, N)$, where $N_\mathrm{loc}^2$ is the number of lines on a rank after the transpose.
Only the batched Thomas call changes.
The dense form also allows a second scheme, which our multi-GPU runs use (\cref{sec:multigpu}).
Each rank keeps a block of $N/p_z \times N/p_y \times N/p_x$ points.
An AllGather among the $p_d$ ranks that share lines along direction $d$ provides each rank with the complete lines through its block before a sweep in that direction.
Each rank multiplies those lines by the $N/p_d$ rows of $\Tinv$ for its own points.
Thus, the rank computes the derivative of its own block, and no transpose back is required.
A Thomas solver would solve the complete lines on every rank and discard all but $1/p_d$ of the result.
Each rank receives $p_d - 1$ blocks in the AllGather, whereas the transpose and its inverse exchange about two blocks.
The AllGather moves the same volume as the transposes for $p_d = 2$ and a larger volume for $p_d > 2$.
We timed the transpose scheme on one B200 node with a slab decomposition (\cref{sec:multigpu}), and the strong-scaling runs use the AllGather scheme.

In both schemes, the GEMM and a Thomas solver are parallel over the independent lines on each rank, so their scaling is the same (\cref{sec:multigpu}).
The GEMM retains intra-matrix parallelism in the $N$ dimension and stays compute-bound until the batch height $5N_\mathrm{loc}^2$ decreases below roughly $N$, which a $1024^3$ DNS on 4096 pencils ($5N_\mathrm{loc}^2 = 1280$) still satisfies.
This contrasts with, for example, \compack{}'s PCR, designed for the orthogonal regime where a line is split across ranks: PCR's $O(\log N)$ reduction depth turns into $\log P_{\parallel}$ rounds of MPI exchange, amortizing the $O(N \log N)$ work only when line-parallelism dominates.
The TC GEMM advantage, therefore, carries over into the distributed regime, as Thomas-based production codes already target, without PCR's single-rank tradeoff.

\subsection{Where the reformulation applies}
\label{sec:scope}

The lines batched into one GEMM must share one banded operator $\bT$ that is constant in time.
The operator need not be circulant (\cref{tab:scope}).

\begin{table}[tbph]
  \centering
  \caption{Applicability of the dense reformulation.}
  \label{tab:scope}
  \small
  \begin{tabular}{p{0.30\linewidth} p{0.32\linewidth} p{0.28\linewidth}}
    \toprule
    Setting & What changes & Tested in \\
    \midrule
    Periodic, uniform grid & nothing; $\Tinv$ is circulant & all benchmarks \\
    Non-periodic, boundary closures & contents of $\Tinv$; closures enter $\bT$ and $\bS$ & \cref{sec:e2e_accuracy}, 1D tests \\
    Stretched or mapped grid & a pointwise metric factor after the GEMM & \cref{sec:e2e_accuracy}, 1D tests \\
    Compact coefficients on a non-uniform physical grid & contents of $\Tinv$ only & not tested (changes as in the non-periodic row) \\
    Different boundary types on different lines & one $\Tinv$ per line class, one GEMM per class & not tested \\
    Moving or adapted meshes & recompute $\Tinv$ at each remesh, $O(N^3)$ & inversion cost only, \cref{sec:tinv} \\
    Solution-dependent or time-varying implicit operators; implicit part of IMEX or implicit time integration & $\bT$ changes every step, or the implicit system is not $\bT$ & not applicable \\
    \bottomrule
  \end{tabular}
\end{table}

The approach thus covers the explicitly advanced compact-FD spatial operators of structured-grid DNS and LES codes, including wall-bounded configurations on stretched grids, although our tests on non-periodic and stretched grids are one-dimensional (\cref{sec:e2e_accuracy}) and the Taylor--Green runs are triply periodic.

\subsection{Dense solve operator and fused derivative-and-filter operator}
\label{sec:fused_operators}

The dense solve uses the precomputed inverse $\Tinv$ to replace the implicit banded solve $\bT\bff' = \br$ with a dense matmul $\bff' = \br\,\Tinv^{\mathsf T}$; the explicit stencil step $\br = \bS\bff$ remains as a separate (bandwidth-light) kernel, as in a standard two-step solver.
The fused derivative-and-filter operator is
\begin{equation}
  \bM_f = \bF^{-1} \bS_f \Tinv,
  \label{eq:Mf_def}
\end{equation}
which folds a compact Pad\'e spectral filter (LHS $\bF$, RHS stencil $\bS_f$) into the dense solve, so that a single GEMM against $\bM_f$ applied to $\br = \bS\bff$ produces a filtered derivative.
The GEMM cost equals that of the derivative-only GEMM because the operator dimensions are unchanged.
$\bM_f$ filters the derivative, not the solution, and \cref{sec:e2e_results} reports its cost.
For periodic constant-coefficient operators it adds no dissipation, so it cannot replace the solution filter of conventional codes, which our accuracy runs apply separately (\cref{sec:e2e_validated}).

\section{Implementation}
\label{sec:impl}

\subsection{Building \texorpdfstring{$\Tinv$}{T-inverse}}

\begin{algorithm}[H]
\caption{Build precomputed $\Tinv$ (offline, once at startup).}
\label{alg:build_tinv}
\begin{algorithmic}[1]
\Require grid size $N$; compact-scheme coefficients $\alpha$, $\beta$; target dtype (floating-point data type: FP16, TF32, or FP8~E4M3)
\Ensure $\Tinv$ stored row-major in target dtype
\State $\bT \leftarrow I_N$
\State $\bT \leftarrow \bT + \alpha\,\mathrm{circ}(\ve{e}_{-1}+\ve{e}_{+1})$ \Comment{tridiagonal off-diagonals}
\If{$\beta \neq 0$}
  \State $\bT \leftarrow \bT + \beta\,\mathrm{circ}(\ve{e}_{-2}+\ve{e}_{+2})$ \Comment{pentadiagonal off-diagonals}
\EndIf
\State \Return $(\bT^{-1})^{\mathsf T}$ cast to dtype \Comment{transpose for row-major GEMM convention}
\end{algorithmic}
\end{algorithm}

\Cref{alg:build_tinv} summarizes the offline construction procedure.
Here $\mathrm{circ}(\ve{v})$ denotes the $N\times N$ circulant matrix whose first row is $\ve{v}^{\mathsf T}$, and $\ve{e}_k$ is the unit vector with a 1 in the $k$-th cyclic position; $\mathrm{circ}(\ve{e}_{-1}+\ve{e}_{+1})$ therefore places 1s on the first super- and sub-diagonals with periodic wrap, giving the tridiagonal off-diagonal structure of $\bT$.
We invert in FP64 (\cref{sec:tinv}) then cast to the target storage precision (FP16, TF32, or FP8 E4M3).
The matrix is transposed once, so the GEMM's row-major convention produces $\bR \Tinv^{\mathsf T}$.
The $\beta=0$ branch handles tridiagonal schemes; $\beta=1/20$ switches to the 10th-order pentadiagonal scheme.

The computation is dispatched via a single \texttt{cublasGemmEx} call on NVIDIA devices~\cite{cublas2026} or \texttt{hipblasLtMatmul} on AMD ones~\cite{hipblaslt2026}.
The GEMM call computes $\bR\,\Tinv^{\mathsf T}$ with precision-specified operands and accumulator. 
For $N = 1024$ with the full 5-variable (one density, three momenta, one energy) batch ($M = 5 \cdot 1024^2$, $K = N = 1024$), this call takes \qty{2.66}{\milli\second} per variable per direction on H200 with FP16 operands and FP32 accumulator (\cref{tab:headline}).
Swapping in TF32 or FP8 variants of $\Tinv$ gives \qty{5.61}{\milli\second} per variable (TF32) or \qty{1.76}{\milli\second} per variable (FP8).

We fuse the time-step update into the GEMM via the library scaling arguments $\alpha_g$ and $\beta_g$ as
\begin{equation}
  \bU \leftarrow \beta_g \bU + \alpha_g \bR \Tinv^{\mathsf T},
  \qquad \beta_g = 1,\ \alpha_g = -\Delta t.
\end{equation}
Passing $\bU$ directly as the output buffer $C$ writes the updated state in place.
The solve requires no intermediate buffer and no second kernel launch, yielding a \qty{10}{\percent} end-to-end speedup over the unfused path.
In practice, this is still a single \texttt{cublasGemmEx} or \texttt{hipblasLtMatmul} executing $C \leftarrow \alpha_g AB + \beta_g C$ with left operand $A=\bR$, right operand $B=\Tinv^{\mathsf T}$, and in-place output $C=\bU$.

For $y$ and $z$, consecutive points along a line are separated in memory by a fixed stride, so the $5N^2$ lines cannot be treated as a contiguous block.
We use \texttt{cublasGemmStridedBatchedEx} on NVIDIA (or \texttt{hipblasGemmStridedBatchedEx} on AMD), which executes $N$ independent GEMMs of shape $(5N, N) \times (N, N)$ in a single call by accessing each matrix pair at a fixed memory offset from the previous one.
This avoids an explicit data-transpose pass that would otherwise be needed to make $y$ or $z$ lines contiguous before the multiply.
All six sweeps (three inviscid, three viscous) reuse this set of three kernel variants.

\subsection{Fused Pad\'{e} filter}
\label{sec:fused_filter}

High-order compact-FD DNS codes typically use a low-pass filter to suppress aliasing instabilities, either as the primary stabilization mechanism or as a complement to staggered viscous-flux discretization~\cite{song2024}.
The standard approach~\cite{visbal2002,gaitonde2000} applies a compact Pad\'{e} filter to the solution after each time step or stage:
\begin{equation}
  \alpha_f \hat{f}_{i-1} + \hat{f}_i + \alpha_f \hat{f}_{i+1}
  = \sum_{n=0}^{3} \frac{a_n}{2}\bigl(f_{i-n} + f_{i+n}\bigr),
  \label{eq:pade_filter}
\end{equation}
where $\hat{f}_i$ is the filtered value at point $i$, $\alpha_f \in [0, 0.5)$ controls the rolloff, and the symmetric stencil weights $a_n$ (with $n = 0, 1, 2, 3$) are the explicit-side coefficients chosen so that the transfer function below satisfies $G(0) = 1$ (mean preservation) and $G(\pi) = 0$ (removal of the grid-scale Nyquist mode).
Substituting the discrete Fourier mode $f_j = e^{ikjh}$, where $k$ is the wavenumber and $h$ the grid spacing of \cref{eq:cfd_pointwise}, gives the spectral transfer function
\begin{equation}
  G(\xi)
  = \frac{\displaystyle\sum_{n=0}^{3} a_n \cos(n\xi)}{1 + 2\alpha_f \cos\xi},
  \qquad \xi = kh \in [0,\pi].
  \label{eq:pade_transfer}
\end{equation}
For $\alpha_f$ close to $0.5$, the rolloff is steep near $\xi = \pi$.
When $\alpha_f = 0.49$, $G \ge 0.99$ for $\xi \le 0.62\pi$ and $G \ge 0.5$ for $\xi \le 0.94\pi$.

Applying the Pad\'{e} filter involves a tridiagonal solve with LHS matrix $\bF$ (the filter's $\alpha_f$-tridiag) and RHS matrix $\bS_f$ (the symmetric stencil weights; distinct from the derivative RHS $\bS$).
A Thomas solver requires a second tridiagonal solve per direction, which doubles the solve cost.
For a filter applied to a computed derivative, as in the vortex study of \cref{sec:vortex_precision}, the TC approach folds it into the derivative without an additional GEMM via the precomputed matrix
\begin{equation}
  \bM_f = \bF^{-1} \bS_f \Tinv,
  \label{eq:fused_matrix}
\end{equation}
which replaces $\Tinv$ in the GEMM call (\cref{sec:fused_operators}).
Measured execution overhead relative to the bare derivative-only kernel ranges from ${\sim}5$--$20\%$ on H200 (where both paths are compute-bound) to ${\sim}70$--$160\%$ on B200 for FP16 and FP8, where B200's faster compute exposes the $\beta_g=1$ C-read traffic as a bandwidth bottleneck; TF32 remains compute-bound on both platforms and incurs ${\sim}20\%$ overhead.
The overhead comes from the fused-update mode, with its FP32 accumulator and $\beta_g=1$ read-modify-write of the state.
In the full right-hand side, where the derivative-only GEMMs also fuse the update, the filtered GEMM takes 0.99 to 1.01 times the derivative-only time for $N \ge 512$ (\cref{tab:e2e_filter}).

\section{Numerical accuracy and precision behavior}
\label{sec:precision}

For periodic boundary conditions $\bT$ is circulant; we denote its $N$ eigenvalues by $\lambda_k$ (the $k$-th discrete Fourier mode of the circulant first row), which read
\begin{equation}
  \lambda_k = 1 + 2\alpha\cos(2\pi k/N)
                + 2\beta\cos(4\pi k/N),
  \quad k = 0,\ldots,N-1,
  \label{eq:T_eigenvalues}
\end{equation}
and we write $\lambda_{\max}$ and $\lambda_{\min}$ for the largest and smallest of these.
Differentiating the eigenvalue with respect to $k$ gives critical points at $\sin(2\pi k/N)=0$ (always) and at $\cos(2\pi k/N)=-\alpha/(4\beta)$ (when $|\alpha|\le 4|\beta|$); for the schemes used here the latter falls outside $[-1,1]$, so the extrema are at $k=0$ (all cosines $+1$) and $k=N/2$ (first cosine $-1$, second $+1$), giving the closed-form condition number
\begin{equation}
  \kappa(\bT)
    = \frac{\lambda_{\max}}{\lambda_{\min}}
    = \frac{1 + 2\alpha + 2\beta}{1 - 2\alpha + 2\beta},
  \label{eq:kappa_formula}
\end{equation}
which is independent of $N$.

Evaluating \cref{eq:kappa_formula} for the three operators tested here gives $\kappa(\bT) = 5$ (6th-order tridiagonal first derivative, $\alpha=1/3$), $15/7 \approx 2.14$ (6th-order tridiagonal second derivative, $\alpha=2/11$), and $21$ (10th-order pentadiagonal, $\alpha=1/2$, $\beta=1/20$).
Evaluating the condition number for $N \in \{256, 512, 1024\}$ gives values that match the theory to four significant figures.
Removing the periodic wrap-around entries changes $\kappa$ only in the fourth significant figure.
A consistent non-periodic boundary closure changes it more.
For the third-order boundary row and fourth-order Pad\'e next-to-boundary row of \citet{lele1992}, the sixth-order first derivative has $\kappa(\bT) = 15.97$, independent of $N$.
The wrap-removed case follows from eigenvalue perturbation bounds for a symmetric rank-two change, which shift eigenvalues by at most $O(1/N)$~\cite{golub2013}.
The Lele closure is not symmetric, since its boundary row couples to its neighbor with weight 2.
The forward-error bound below holds for it with $\kappa = 15.97$.

Rounding $\Tinv$ causes a forward error that we bound as follows.
All matrix and vector norms in this analysis are Frobenius (the entrywise root-sum-square of the matrix entries); the corresponding 2-norm bounds pick up at most a factor of $\sqrt{N}$ when converting~\cite{higham2002}.
Let $\widetilde{\bT}^{-1}$ be $\Tinv$ rounded to precision~$\varepsilon = 2^{1-p}$, the spacing between $1$ and the next representable floating-point number for a $p$-bit significand (the IEEE~754 normalized formats include an implicit leading $1$ that counts toward $p$); the worst-case relative rounding error from round-to-nearest is half of $\varepsilon$, the unit roundoff $u = \varepsilon/2$.
Since the GEMM accumulates in FP32, the dominant error source is the quantization of $\Tinv$'s elements, not the accumulation: a length-$N=1024$ inner product accumulated in FP32 admits a standard backward bound of $\sim N u_{\text{FP32}} \sim \num{6e-5}$~\cite{blanchard2020} (with $u_{\text{FP32}} = 2^{-24}$), two orders of magnitude smaller than the $\sim\!\!\num{e-3}$ FP16/TF32 input quantization.
The computed solution $\widetilde{\bff}' = \widetilde{\bT}^{-1}\br$ satisfies
\begin{equation}
  \|\bff' - \widetilde{\bff}'\| \, / \, \|\bff'\|
  \leq \kappa(\bT)\,\varepsilon.
  \label{eq:forward_error}
\end{equation}
Assuming elementwise rounding of $\Tinv$ to precision $\varepsilon$ induces a perturbation satisfying $\|\Tinv - \widetilde{\bT}^{-1}\| \leq \varepsilon\|\Tinv\|$~\cite{higham2022}, the standard line of reasoning gives
\begin{equation}
  \begin{aligned}
  \|\bff'-\widetilde{\bff}'\| &=
  \|(\Tinv - \widetilde{\bT}^{-1})\br\| \\ &\leq
  \varepsilon\|\Tinv\|\,\|\br\| \\ &\leq
  \varepsilon\|\Tinv\|\,\|\bT\|\,\|\bff'\| \\ &=
  \varepsilon\kappa(\bT)\|\bff'\|,
  \end{aligned}
\end{equation}
where the second inequality uses
\begin{equation}
  \|\br\| = \|\bT\bff'\| \leq
  \|\bT\| \|\bff'\|.
\end{equation}
TF32 and FP16 both use a 10-bit mantissa on tensor cores (10 explicit bits; $\varepsilon = 2^{-10} \approx 10^{-3}$), yielding an identical bound~\cite{haidar2018}: for the worst-case 10th-order pentadiagonal scheme ($\kappa = 21$), $\kappa\,\varepsilon \lesssim \num{2.1e-2}$; for the 6th-order tridiagonal ($\kappa = 5$), $\kappa\,\varepsilon \lesssim \num{5e-3}$.
The two formats differ in exponent range: TF32 retains FP32's 8-bit exponent (range $\approx 10^{\pm38}$), while FP16 has only a 5-bit exponent (range $\approx 10^{\pm4}$); for the well-conditioned $\Tinv$ entries here ($|\Tinv_{ij}| \lesssim 1$) neither format overflows at the high end nor falls below the smallest representable normal value at the low end (where smaller numbers would round to zero, the ``flush-to-zero'' behavior of the tensor-core path), but the narrower FP16 exponent field can overflow for operators with entries of larger magnitude.
FP8 E4M3~\cite{micikevicius2022} has a 3-bit mantissa ($\varepsilon = 2^{-3} = 0.125$), giving $\kappa\,\varepsilon \lesssim 21 \times 0.125 \approx 2.6$.
An FP8 solve therefore needs precision recovery before it can be used in CFD studies.

This bound describes the solve stage for a given right-hand side $\br$.
It is deliberately separate from the conditioning of the full derivative map from field values to derivatives, because the explicit stencil $\br=\bS\bff$ has its own wavenumber-dependent amplification and cancellation behavior~\cite{lele1992}.
The $N$-independence of $\kappa(\bT)=\kappa(\Tinv)$ means the inverse-solve stage does not become worse as the grid is refined.

The fused operator $\bM_f = \bF^{-1}\bS_f\Tinv$ amplifies rounding errors more than $\Tinv$ alone because the filter LHS $\bF$ is poorly conditioned.
For $\alpha_f = 0.49$, $\bF$ has eigenvalues $1 + 2\alpha_f\cos(2\pi k/N)$, giving $\kappa(\bF) \approx (1+2\alpha_f)/(1-2\alpha_f) = 99$ by the same eigenvalue argument as for $\bT$.
A strict matrix condition number for $\bM_f$ is not meaningful here because $\bS_f$ has a zero eigenvalue at $k=N/2$ by construction (the filter is designed to remove the highest representable wavenumber, $G(\pi)=0$), so $\bM_f$ is singular; what matters operationally is the multiplicative amplification of rounding error, which is bounded above by $\kappa(\bF)\,\kappa(\Tinv)$ and raises the TF32/FP16 estimate to $\sim\!\!2$, which is $O(1)$ and problematic for long integrations.
The Taylor--Green runs of \cref{sec:tgv} do not use $\bM_f$.
Their solution filter $\bF^{-1}\bS_f$ is treated in \cref{sec:e2e_validated}.

We compare TF32 GEMMs with the FP32 baselines of \xcompact{} and \compack{}.
The TF32 path takes FP32 inputs and rounds them to TF32 on the tensor cores (${\sim}\qty{495}{\tflops}$ dense on H200).
TF32's 10-bit mantissa is narrower than IEEE FP32's 23-bit, so a single TF32 solve is roughly three orders of magnitude less accurate than an FP32 solve (\cref{tab:precision_recovery}).
The accumulator is full FP32, and in the Taylor--Green runs TF32/32 closely matches FP32/32 (\cref{tab:tgv_mach}), consistent with~\citet{karp2025}.

At short integration times, TF32 and FP16 GEMMs paired with FP32 state storage produce $L_2$ errors within the third digit of IEEE FP32 GEMM.
Per-step error compounds at most linearly in the time-step count $N_t$ for stable explicit schemes, so a gap to FP32/32 appears only over long integration windows; \cref{sec:tgv} reports the measured trajectory error over a full Taylor--Green vortex run.

\subsection{Cost of recovering FP32 accuracy}
\label{sec:precision_recovery}

When an application needs every solve to match FP32, classical iterative refinement~\cite{carson2018,higham2022} recovers that accuracy.
One step reads
\begin{equation}
  \widetilde{\ve{d}} = \widetilde{\Tinv}(\bS\bff), \quad
  \br_\text{res} = \bS \bff - \bT \widetilde{\ve{d}}, \quad
  \ve{c} = \widetilde{\Tinv}\br_\text{res}, \quad
  \ve{d} = \widetilde{\ve{d}} + \ve{c}.
  \label{eq:iter_refine}
\end{equation}
The residual uses the banded $\bS$ and $\bT$ and costs one streaming pass over the data.

For $k$ refinement steps, the cost is
\begin{equation}
  t_\text{IR} = t_\text{GEMM,low} + k\,\bigl(t_\text{res} + t_\text{GEMM,corr}\bigr),
  \qquad
  t_\text{res} \approx \frac{V_\text{res}}{\eta_\text{res}\, B},
  \label{eq:ir_cost}
\end{equation}
where the residual and the update $\ve{d} = \widetilde{\ve{d}} + \ve{c}$ stream roughly $V_\text{res} = 24$ bytes per point in FP32 and $\eta_\text{res}$ is the fraction of HBM bandwidth $B$ they use.
Each step multiplies the error by at most ${\sim}\kappa(\bT)\,u_\text{corr}$, where $u_\text{corr}$ is the unit roundoff of the correction GEMM.
The low-precision solve starts with relative error $e_0 \approx \kappa(\bT)\,\varepsilon_\text{low}$ (\cref{eq:forward_error}).
The target is the FP32 accumulation error $e_\text{target} \approx N u_\text{FP32} \approx \num{6e-5}$ (\cref{sec:precision}).
Reaching it takes $k = \lceil \log(e_\text{target}/e_0) / \log(\kappa(\bT)\,u_\text{corr}) \rceil$ steps.
For TF32 corrections, $\kappa u \approx \num{2.4e-3}$ for the sixth-order operator, which gives $k=1$ from a TF32 or FP16 start and $k=2$ from an FP8 start, as measured in \cref{tab:precision_recovery}.

\begin{table}[tbph]
  \centering
  \caption{
    Cost and accuracy of recovering FP32 accuracy for a single $x$-direction compact-FD solve on H200 and B200.
    ``$\times$~TF32'' is the time relative to a raw TF32 TC GEMM on the same GPU.
    ``Max abs.\ error'' is $\max_i |d_i - d_i^{\text{FP64}}|$ with respect to an FP64 reference on the same input (hardware independent).
    $N=512$ rows use the full 5-variable batch ($5N^2$ lines); $N=1024$ rows use a single-variable batch ($N^2$ lines) for the memory reason given in \cref{sec:limitations}.
    Refinement uses TF32 GEMMs for the correction; FP8 is E4M3.
  }
  \label{tab:precision_recovery}
  \small
  \setlength{\tabcolsep}{4pt}
  \begin{tabular}{l c rr rr c}
    \toprule
    & & \multicolumn{2}{c}{Time (ms)} & \multicolumn{2}{c}{$\times$~TF32} & \\
    \cmidrule(lr){3-4}\cmidrule(lr){5-6}
    Method & Refine steps & H200 & B200 & H200 & B200 & Max abs.\ error \\
    \midrule
    \multicolumn{7}{l}{$N = 512$ ($5 \times 512^2 = \num{1310720}$ lines)} \\
    FP8\phantom{2} & 0 & 0.70 & 0.35 & 0.22 & 0.31 & 5.2e+02 \\
    FP16 & 0 & 0.89 & 0.55 & 0.28 & 0.48 & 3.1e-01 \\
    TF32 & 0 & 3.21 & 1.14 & 1.00 & 1.00 & 1.5e-01 \\
    FP8\phantom{2} & 2 & 24.00 & 17.47 & 7.47 & 15.36 & 1.1e-04 \\
    FP16 & 1 & 10.96 & 7.73 & 3.41 & 6.80 & 1.4e-04 \\
    TF32 & 1 & 10.34 & 5.73 & 3.22 & 5.04 & 1.1e-04 \\
    \cmidrule(lr){1-7}
    FP32 (no TC) & 0 & 13.64 & 11.07 & 4.25 & 9.74 & 1.1e-04 \\
    \midrule
    \multicolumn{7}{l}{$N = 1024$ ($1024^2 = \num{1048576}$ lines)} \\
    FP8\phantom{2} & 0 & 1.82 & 0.73 & 0.26 & 0.25 & 8.6e+02 \\
    FP16 & 0 & 2.69 & 1.36 & 0.39 & 0.47 & 5.8e-01 \\
    TF32 & 0 & 6.89 & 2.90 & 1.00 & 1.00 & 3.2e-01 \\
    FP8\phantom{2} & 2 & 40.66 & 30.01 & 5.90 & 10.35 & 2.8e-04 \\
    FP16 & 1 & 19.23 & 13.85 & 2.79 & 4.77 & 4.0e-04 \\
    TF32 & 1 & 20.23 & 11.23 & 2.94 & 3.87 & 1.8e-04 \\
    \cmidrule(lr){1-7}
    FP32 (no TC) & 0 & 42.31 & 33.85 & 6.14 & 11.67 & 2.4e-04 \\
    \bottomrule
  \end{tabular}
\end{table}

Fitting \cref{eq:ir_cost} to the TF32 rows gives $\eta_\text{res}$ of \qtyrange{58}{86}{\percent}, as expected for a pass with no recurrence.
TF32 with one step uses two TF32 GEMMs and one residual pass in place of the FP32 GEMM on the vector units and, at the same accuracy, costs \qtyrange{33}{52}{\percent} of an FP32 GEMM on B200 and \qtyrange{48}{76}{\percent} on H200.
One step from TF32 is faster whenever the FP32 GEMM takes longer than $2 + t_\text{res}/t_\text{GEMM,low}$ TF32 GEMMs.
In \cref{tab:precision_recovery} this threshold is 2.9 to 5.0, and the FP32 GEMM takes 4.3 to 11.7.
An FP8 start needs two steps and costs 1.6 to 1.8 times an FP32 GEMM at $N=512$ and 0.9 to 1.0 times at $N=1024$, at least twice the cost of TF32 with one step.

For all 24 field solves of one RHS (15 inviscid, 9 viscous), \cref{eq:ir_cost} with the measured component times predicts \qty{29.8}{\milli\second} per RHS for TF32/32 with one refinement step at $N=512$ on B200, $2.8\sx$ faster than Thomas, and \qty{51.4}{\milli\second} ($1.8\sx$) on H200.
For an isolated solve at $N=1024$, TF32 with one step takes \qty{20.23}{\milli\second} on H200 and \qty{11.23}{\milli\second} on B200, compared with \qty{19.04}{\milli\second} and \qty{14.13}{\milli\second} for the FP32 \xcompact{} solve (\cref{tab:headline}).
Per-solve FP32 accuracy thus removes the isolated-solve advantage on H200 at this size and reduces it to $1.3\sx$ on B200.
The configurations validated in \cref{sec:e2e_accuracy} run without refinement, which only applications with accuracy requirements beyond the Taylor--Green and vortex tests would need.

\section{Experimental setup}
\label{sec:setup}

This section describes the hardware, test cases, baselines, and measurement conventions for the results of \cref{sec:perfmodel,sec:results,sec:e2e}.

\subsection{Hardware and software}

We use four GPUs, two with NVIDIA tensor cores and two with AMD matrix cores (\cref{tab:hardware}).
Every utilization figure in this paper is a fraction of a dense datasheet peak or bandwidth in that table.
cublasLt dispatches the GEMMs on NVIDIA and hipBLASLt on AMD (\cref{sec:impl}).
H200 runs use NVHPC~25.5 with CUDA~12.9, B200 runs NVHPC~25.9, MI350X runs ROCm~7.2.0, and the MI300A right-hand-side runs ROCm~7.2.1.
Single-GPU results use one device of a multi-GPU node, and \cref{sec:multigpu} describes the nodes of the multi-GPU runs.

\begin{table}[tbph]
  \centering
  \caption{
    GPUs used in this work.
    $B_\text{mem}$ is the peak HBM bandwidth, and the remaining columns give the dense peak arithmetic rate of each precision~\cite{nvidia_h200_ds,nvidia_b200_ds,amd_mi300a_ds,amd_mi350x_ds}.
    FP32 runs on the vector units; TF32, FP16, and FP8 run on the tensor cores or matrix cores.
    The TF32-class rate of MI300A is available via rocBLAS but not via hipBLASLt (\cref{sec:amd}), and MI350X has no such tier.
  }
  \label{tab:hardware}
  \begin{tabular}{l r r rrrr}
    \toprule
    & HBM & $B_\text{mem}$ & \multicolumn{4}{c}{Dense peak (TFLOPS)} \\
    \cmidrule(lr){4-7}
    GPU & (GB) & (TB/s) & FP32 & TF32 & FP16 & FP8 \\
    \midrule
    NVIDIA H200 & 141 & 4.8 & 67 & 495 & 989 & 1979 \\
    NVIDIA B200 & 180 & 8.0 & 75 & 1100 & 2250 & 4500 \\
    AMD MI300A & 128 & 5.3 & 123 & 490 & 981 & 1961 \\
    AMD MI350X & 288 & 8.0 & 144 & --- & 2310 & 4614 \\
    \bottomrule
  \end{tabular}
\end{table}

\subsection{Test cases}

The measurements are divided into five groups.
\begin{itemize}
  \item \emph{Isolated solve} (\cref{sec:results}): one compact-FD line solve applied to the $N^2$ lines of one variable along one direction, for $N \in \{256, 512, 1024\}$, with the sixth-order tridiagonal and tenth-order pentadiagonal schemes of \cref{sec:equations}.
  \item \emph{Right-hand side} (\cref{sec:e2e_results}): one evaluation of the compressible Navier--Stokes right-hand side of \cref{sec:e2e_equations} on an $N^3$ grid, which contains 24 such solves.
  \item \emph{Complete time step} (\cref{sec:e2e_validated}): a TVD--RK3 step with the Pad\'e solution filter applied after each stage.
  \item \emph{Accuracy}: the Taylor--Green vortex at $\Rey = 1600$ and Mach numbers from $0.1$ to $1.25$ (\cref{sec:tgv,sec:mach}), one-dimensional tests on non-periodic and stretched grids (\cref{sec:nonperiodic_tests}), and the isentropic vortex (\cref{sec:vortex_precision}).
  \item \emph{Multi-GPU strong scaling} (\cref{sec:multigpu}): the six GEMM sweeps of one right-hand side at $N=1024$ on up to eight GPUs.
\end{itemize}

\subsection{Baselines}

\Cref{tab:baselines} lists the banded solvers we compare with the GEMM.
We rebuilt the published codes and measured them on the same devices as the GEMM.
The vendor libraries cuSPARSE and rocSPARSE provide tridiagonal solvers in FP32 and FP64 for non-periodic systems (\cref{sec:vendor}).
Neither \xcompact{} nor \compack{} supports HIP, so the AMD comparisons use our Thomas kernel.

\begin{table}[tbph]
  \centering
  \caption{
    Baseline solvers.
    The Thomas kernels of this work read and write FP16 line data and compute in FP32.
  }
  \label{tab:baselines}
  \small
  \begin{tabular}{p{0.26\linewidth} p{0.30\linewidth} l l l}
    \toprule
    Baseline & Algorithm & Precision & GPUs & Used in \\
    \midrule
    \xcompact{}~\cite{akkurt2025} & DistD2-TDS, batched Thomas & FP32, FP64 & H200, B200 & \cref{tab:headline} \\
    \xcompact{} with our pentadiagonal extension & batched pentadiagonal Thomas & FP32, FP64 & H200, B200 & \cref{tab:headline} \\
    \compack{}~\cite{song2022,song2024} & parallel cyclic reduction & FP32, FP64 & H200, B200 & \cref{tab:headline} \\
    CUDA Thomas kernel (this work) & periodic Thomas with Sherman--Morrison correction, one thread per line & FP16 & H200, B200 & \cref{tab:e2e,tab:validated}, \cref{fig:traffic} \\
    HIP Thomas kernel (this work) & coalesced Thomas, periodic and non-periodic variants & FP16 & MI300A, MI350X & \cref{tab:amd,tab:e2e}, \cref{fig:traffic} \\
    cuSPARSE & batched and multiple-right-hand-side tridiagonal solvers & FP32 & H200 & \cref{tab:vendor} \\
    rocSPARSE & batched and multiple-right-hand-side tridiagonal solvers & FP32 & MI300A, MI350X & \cref{tab:vendor} \\
    \bottomrule
  \end{tabular}
\end{table}

\subsection{Measurement conventions}

The notation X/Y denotes GEMM operands in precision X and stored state in precision Y, so FP16/32 means FP16 GEMMs with the conserved variables in FP32.
Isolated-solve times are per variable and per sweep direction.
Each time is the mean of 20--100 repetitions after warm-up.
Times are measured between device synchronizations on NVIDIA and with HIP events on AMD.
Repeated H200 runs within one job agree to within \qty{1.3}{\percent}.
For five H200 nodes, the right-hand-side times agree to within \qty{1.4}{\percent} at $N=256$ and $512$ and to within \qty{6}{\percent} at $N=1024$.
Three MI300A runs of each right-hand side agree to within \qty{4}{\percent}.
Every table names the baseline for its speedups.
The DRAM traffic is measured with hardware counters via Nsight Compute on H200 and rocprofv3 on MI350X (\cref{sec:datavolume}).

\section{Performance model and computational tradeoffs}
\label{sec:perfmodel}

We next model the GEMM performance of \cref{eq:gemm}, dispatched as a single vendor-library call (see \cref{sec:impl}).

\subsection{Roofline placement}

The roofline model~\cite{williams2009} caps attainable performance at the smaller of the peak compute throughput and the product of peak memory bandwidth with the kernel's arithmetic intensity (AI, or FLOPs per byte of memory traffic).
The ridge point is where the two ceilings meet.
A kernel whose AI exceeds the ridge-point AI is compute-bound, not memory-bandwidth-bound.

For a problem with $N = 1024$ (so $M = 5N^2$ and $K = N_\mathrm{col} = N$), the GEMM has
\begin{align*}
  \text{FLOPs} &= 2 M K N_\mathrm{col} = \num{1.10e13}, \\
  \text{Bytes} &= 2(MK + K N_\mathrm{col} + M N_\mathrm{col}) = \num{2.14e10}, \\
  \text{AI}    &= \qty{512}{\flopsperbyte}.
\end{align*}
The dense FP16 tensor-core peak of H200 is \qty{989}{\tflops} and its HBM3e peak is \qty{4.8}{\tera\byte\per\second}~\cite{nvidia_h200_ds}, giving a roofline crossover at $\text{AI} \approx \qty{206}{\flopsperbyte}$.
The corresponding figures for B200 are \qty{2250}{\tflops} dense FP16 and \qty{8}{\tera\byte\per\second}~\cite{nvidia_b200_ds}, raising the ridge to $\text{AI} \approx \qty{281}{\flopsperbyte}$.
The derivative-only kernel ($\beta_g=0$, write-only output $C$) has $\text{AI} = 512$.
The fused-update path of \cref{sec:impl} ($\beta_g=1$, $C$ read and written) adds one $M N_\mathrm{col}$ read, giving $\text{AI} \approx 342$~\unit{\flopsperbyte} for an FP16 $C$, above the ridge on both architectures.
If $C$ is FP32, the read-modify-write lowers it to ${\sim}205$, at the H200 ridge and below the B200 ridge (\cref{sec:fused_filter}).
Thomas and PCR are bandwidth-bound, at ${\sim}\qty{0.6}{\flopsperbyte}$ in FP32 and \qty{1.2}{\flopsperbyte} in FP16 for a single read and write per point, consistent with~\citet{laszlo2016}.
Published batched-tridiagonal GPU implementations report ${\sim}11$--$66\%$ of HBM peak~\cite{zhang2010,laszlo2016,carroll2021}.
The band comes from batch-aware solvers, namely the shared-LHS variant of~\citet{carroll2021} and \xcompact{} DistD2-TDS, for which \citet{akkurt2025} report up to \qty{66}{\percent} of HBM bandwidth.
The elimination recurrence pins memory-level parallelism per line to one regardless of batch size, capping achievable concurrency at (warps in flight)~$\times$~(in-flight loads per warp)~\cite{volkov2016}.
The GEMM kernel is compute-bound for all reasonable precision tiers (down to FP8), so swapping in FP8 tensor cores at \qty{1979}{\tflops} (dense) shortens its time by a further $1.5\sx$ on H200 and $1.8\sx$ on B200 (\cref{tab:headline}).
A bandwidth-bound solver cannot take advantage of this property.

\subsection{Arithmetic cost breakdown}
\label{sec:flop-cost}

The TC GEMM is $O(N^2)$ per line; total sweep cost is $O(N^4)$.
PCR is $O(N^3 \log N)$; the ratio is $\sim N/\log N$ and asymptotically favors PCR for sufficiently large $N$.
The per-device DNS regime ($N \lesssim 1024$) bounds the practical growth of this ratio; \cref{sec:limitations} discusses the implications.
Despite this asymptotic disadvantage, the TC GEMM is faster than Thomas in the measured range.

Let $W$ denote the total floating-point operation count for a full batch solve (one variable, one coordinate direction).
A single compact-FD solve takes a precomputed RHS vector of length $N$ and solves $\bT \bff' = \br$ for $\bff'$.
This is repeated for $N^2$ independent lines on a 3D grid.
For Thomas (tridiagonal, Order~6), forward elimination touches each row once with one division, one multiplication, and one subtraction (\num{3}~FLOPs/row).
Back-substitution requires one multiplication and one subtraction per row (\num{2}~FLOPs/row), giving $5N$ per system.
For $N^2$ lines, the total is
\begin{equation}
  W_{\text{Thomas,tri}} = 5 N^3.
  \label{eq:flops-thomas-tri}
\end{equation}
For the Thomas pentadiagonal case (order~10), two sub-diagonals increase forward elimination to ${\sim}5$~FLOPs/row; back-substitution with two super-diagonals costs ${\sim}4$ FLOPs/row, giving ${\sim}9N$ per system:
\begin{equation}
  W_{\text{Thomas,penta}} = 9 N^3.
  \label{eq:flops-thomas-penta}
\end{equation}
For the GEMM case (any order/band size), the solve is a dense matrix--vector product $\bff' = \Tinv \br$, a $(N \times N)$ by $(N \times 1)$ multiply costing $2N^2$ FLOPs per system:
\begin{equation}
  W_{\text{GEMM}} = 2 N^4.
  \label{eq:flops-gemm}
\end{equation}
Dividing \cref{eq:flops-gemm} by \cref{eq:flops-thomas-tri,eq:flops-thomas-penta} gives the arithmetic overhead of the reformulation:
\begin{equation}
  \frac{W_{\text{GEMM}}}{W_{\text{Thomas,tri}}}
    = \frac{2N^4}{5N^3} = \frac{2}{5}\,N, \qquad
  \frac{W_{\text{GEMM}}}{W_{\text{Thomas,penta}}}
    = \frac{2N^4}{9N^3} = \frac{2}{9}\,N.
  \label{eq:flop-ratio}
\end{equation}
Since the GEMM reproduces the result of a $5N$-operation recurrence, its extra arithmetic does no useful work.
We therefore compare methods by time to solution or, equivalently, by the useful-work rate $\Pi_\text{u} = W_\text{Thomas}/t$, which charges every method the Thomas operation count.
Hardware FLOP rates, used below, show only how close a kernel runs to its own ceiling.

\begin{table}[tbph]
  \caption{Total FLOPs per solve (one variable, one direction, batch $= N^2$) and GEMM-to-Thomas arithmetic ratio (full $5N^2 \times N$ batch; absolute times in \cref{tab:headline}).
    The GEMM performs $100$--$400\sx$ more arithmetic than tridiagonal Thomas.}
  \label{tab:flop-cost}
  \centering
  \begin{tabular}{r rrr rr}
    \toprule
    & \multicolumn{3}{c}{FLOPs (GF)} & \multicolumn{2}{c}{GEMM / Thomas} \\
    \cmidrule(lr){2-4}\cmidrule(lr){5-6}
    $N$ & Tho.\ tri & Tho.\ penta & GEMM & tri & penta \\
    \midrule
    256 & 0.08 & 0.15 & 8.6 & $102\sx$ & $57\sx$ \\
    512 & 0.67 & 1.21 & 137.4 & $205\sx$ & $114\sx$ \\
    1024 & 5.37 & 9.66 & 2199.0 & $410\sx$ & $228\sx$ \\
    \bottomrule
  \end{tabular}
\end{table}

The costs and tradeoffs of \cref{eq:flop-ratio} are shown in \cref{tab:flop-cost}, including FLOP counts and GEMM-to-Thomas arithmetic ratio.
The absolute TC solve times are reported in \cref{sec:results}.
For $N=1024$ the GEMM performs roughly $400\sx$ more arithmetic than tridiagonal Thomas.

\xcompact{}'s FP32 Thomas solve runs at ${\sim}\qty{0.28}{\tflops}$ on H200, less than \qty{1}{\percent} of the \qty{67}{\tflops} FP32 vector peak (as shown later in \cref{fig:roofline_nvidia}).
The FP16 GEMM runs at ${\sim}\qty{827}{\tflops}$ on H200 tensor cores, \qty{84}{\percent} of the \qty{989}{\tflops} ceiling (${\sim}\qty{1895}{\tflops}$ on B200, \qty{84}{\percent} of \qty{2250}{\tflops}).
Expressing both kernels by their achieved FLOP rates, where $\Pi_{\text{GEMM}}$ lies near the compute ceiling and $\Pi_{\text{Thomas}}$ far below the memory-bandwidth ceiling, the effective speedup on H200 is
\begin{equation}
  S = \frac{\Pi_{\text{GEMM}}}{\Pi_{\text{Thomas}}}
    \frac{1}{\text{FLOP ratio}}
  = \frac{827}{0.28}\, \frac{5}{2N}
  \approx \frac{7400}{N}.
  \label{eq:speedup-model}
\end{equation}
Since $W/\Pi$ is a kernel time, $S$ is simply the ratio of the Thomas time to the GEMM time.
The useful-work rate of the FP16 GEMM on H200 is $\Pi_\text{u} = \qty{2.0}{\tflops}$, compared with \qty{0.28}{\tflops} for \xcompact{} in FP32.

The performance model \cref{eq:speedup-model} uses peak achieved throughput values and ignores memory traffic, kernel launch, and baseline variation overhead, so it is best read as an order-of-magnitude estimate only.
For $N=1024$ it gives $S \approx 7.2\sx$ on H200, equal to the measured FP16 speedup by construction, since both rates were measured at this size.
The model adds only the $1/N$ decline at fixed rates.
Measured TF32 and FP16 speedups range from $3.4\sx$ (TF32, H200) to $12.2\sx$ (FP16, B200) (\cref{sec:results}).
FP16 shortens the GEMM time by $2.1\sx$ relative to TF32, and B200 shortens it by $2.3\sx$ relative to H200, while the Thomas baseline gains $1.35\sx$ on B200.
The TC advantage over the measured Thomas kernels holds as long as the FLOP ratio stays below the throughput ratio $\Pi_{\text{GEMM}}/\Pi_{\text{Thomas}} \approx 3000\sx$ (FP16) or $\approx1400\sx$ (TF32), a threshold not crossed for any $N \le 1024$ (\cref{tab:flop-cost}).

\subsection{DRAM traffic}
\label{sec:datavolume}

Both methods lie below the bandwidth roof at their useful-work rate.
Their times are set by the DRAM traffic they generate and the bandwidth they use.
For one variable and one direction, the compulsory traffic is one read of the right-hand side and one write of the derivative, $V_\text{min} = N^3(s_\text{in}+s_\text{out})$ bytes for element sizes $s_\text{in}$ and $s_\text{out}$, plus $N^2 s_\text{in}$ for the operator, which stays in the L2 cache.
For equal data width, this compulsory traffic is the same for Thomas and for the GEMM.
Dividing it by the measured time gives the effective bandwidth of \cref{tab:datavolume}.

\begin{table}[tbph]
  \centering
  \caption{
    DRAM data volume of the isolated solve (one variable, one direction, $N=1024$).
    $V_\text{min}$ is the compulsory traffic, one read of the right-hand side and one write of the derivative ($N^3(s_\text{in}+s_\text{out})$ bytes; the operator adds \qty{2}{\mega\byte} and stays in L2).
    The effective bandwidth $V_\text{min}/t$ is also given as a fraction of peak HBM bandwidth.
    Times are taken from \cref{tab:headline} and, per variable, from \cref{tab:amd}, with the non-periodic Thomas variant on AMD.
  }
  \label{tab:datavolume}
  \small
  \begin{tabular}{l l l r r r r}
    \toprule
    GPU & Kernel & Prec. & $t$ (ms) & $V_\text{min}$ (GB) & $V_\text{min}/t$ (TB/s) & \% of peak \\
    \midrule
    H200 & \xcompact{} Thomas & FP32 & 19.04 & 8.59 & 0.45 & 9 \\
    H200 & TC GEMM & TF32 & 5.61 & 8.59 & 1.53 & 32 \\
    H200 & TC GEMM & FP16 & 2.66 & 4.30 & 1.62 & 34 \\
    H200 & TC GEMM & FP8 & 1.76 & 3.22 & 1.83 & 38 \\
    \midrule
    B200 & \xcompact{} Thomas & FP32 & 14.13 & 8.59 & 0.61 & 8 \\
    B200 & TC GEMM & TF32 & 2.61 & 8.59 & 3.29 & 41 \\
    B200 & TC GEMM & FP16 & 1.16 & 4.30 & 3.70 & 46 \\
    B200 & TC GEMM & FP8 & 0.66 & 3.22 & 4.88 & 61 \\
    \midrule
    MI300A & HIP Thomas & FP16 & 14.82 & 4.29 & 0.29 & 5 \\
    MI300A & TC GEMM & FP16 & 4.52 & 4.30 & 0.95 & 18 \\
    MI300A & TC GEMM & FP8 & 3.12 & 3.22 & 1.03 & 19 \\
    \midrule
    MI350X & HIP Thomas & FP16 & 9.57 & 4.29 & 0.45 & 6 \\
    MI350X & TC GEMM & FP16 & 2.11 & 4.30 & 2.04 & 25 \\
    MI350X & TC GEMM & FP8 & 1.62 & 3.22 & 1.99 & 25 \\
    \bottomrule
  \end{tabular}
\end{table}

\begin{figure}[tbph]
  \centering
  \includegraphics{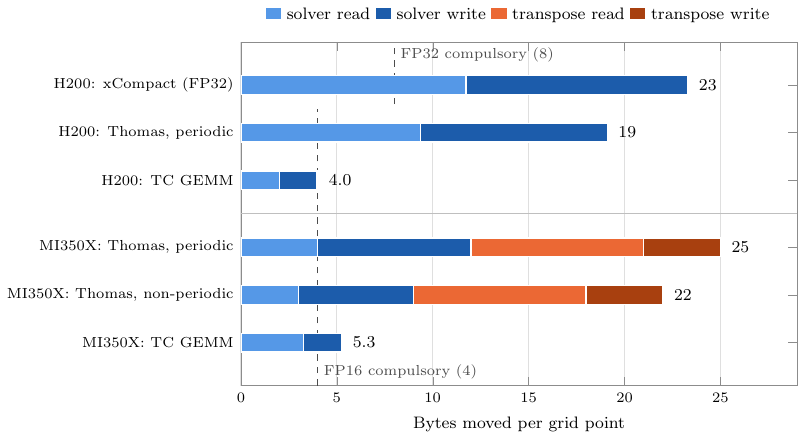}
  \caption{
    Bytes moved per grid point by the isolated FP16 solve (one direction), from hardware counters: L2-to-fabric traffic on MI350X at $N=1024$, and HBM traffic on H200 at $N=512$.
    The dashed line is the compulsory traffic of one read and one write per point.
    The \xcompact{} bar is FP32 on a $1024 \times 512 \times 512$ grid, where the compulsory traffic is 8 bytes per point.
  }
  \label{fig:traffic}
\end{figure}

Most of the gap comes from practical Thomas kernels moving several times the compulsory traffic.
Hardware counters on MI350X show the coalesced periodic Thomas solve moving ${\sim}25$ bytes per point at $N=1024$ in FP16, where the compulsory traffic is 4.
Of these, 12 come from the solve kernel (9 for the non-periodic variant), whose forward sweep spills an intermediate and whose periodic Sherman--Morrison correction makes a further pass.
The other 13 come from the transposes that coalesce its memory access.
The benchmark needs them because it stores each line contiguously, as the GEMM and the $x$ sweep do.
Along a strided direction a Thomas kernel reads coalesced without transposes and would move roughly as much as the solve kernel alone, 1.7 to 2.3 times the traffic of the GEMM.
The FP16 GEMM moves 5.3 bytes per point, writing exactly the compulsory 2 and re-reading part of its input across output tiles.
For H200, where Nsight Compute reports HBM traffic directly, our FP16 CUDA Thomas kernel (also the baseline of \cref{sec:e2e_results}) moves 19.1 bytes per point at $N=512$ (9.3 read, 9.8 written), which is 4.8 times the compulsory traffic.
The FP16 GEMM moves 4.0, no more than the compulsory traffic, since the \qty{60}{\mega\byte} L2 cache holds $\Tinv$ (\cref{fig:traffic}).

The full right-hand side shows a similar gap.
For $N=512$, hardware counters on MI350X show one RHS evaluation of the FP16 TC path moving \qty{59}{\giga\byte} between the L2 caches and the memory fabric, and the FP16 Thomas path \qty{139}{\giga\byte}.
The solves account for 10 and \qty{39}{\giga\byte} of these totals, and the flux, stencil, data-layout, and state-update kernels account for the rest.
The $2.3\sx$ lower traffic accounts for most of the $2.85\sx$ speedup of this run ($2.8\sx$ in \cref{tab:e2e}).
The counters measure L2-to-fabric traffic, and their read counts can be below the compulsory traffic (the GEMMs of one RHS report \qty{3.9}{\giga\byte} read, less than their inputs).
Thus, the totals do not bound HBM traffic.
The write counts, which equal the compulsory traffic, show the Thomas path writing $2.1\sx$ as much as the TC path.

Both kernels on MI350X stream the bytes they actually move at a similar rate.
From the times of \cref{tab:amd}, the Thomas solve streams at ${\sim}\qty{2.5}{\tera\byte\per\second}$ and the GEMM at ${\sim}\qty{2.7}{\tera\byte\per\second}$, roughly a third of peak.
The $5.2\sx$ speedup over the periodic Thomas solve at $N=1024$ is then $4.8\sx$ less traffic times $1.1\sx$ higher bandwidth.
The $4.5\sx$ over the non-periodic variant in \cref{tab:datavolume} is $4.2 \times 1.1$.
The two effects are closer in size on H200.
Under the profiler at $N=512$, our CUDA Thomas kernel streams its traffic at ${\sim}\qty{1.0}{\tera\byte\per\second}$ (\qty{22}{\percent} of peak) and the GEMM at ${\sim}\qty{2.4}{\tera\byte\per\second}$ (\qty{49}{\percent}), and of the $11\sx$ difference in their times, traffic contributes $4.8\sx$ and bandwidth efficiency $2.3\sx$.
\Cref{tab:datavolume}, which counts only compulsory traffic, combines both effects.
By that measure, the Thomas kernels run at \qtyrange{5}{9}{\percent} of peak on all four GPUs and the GEMMs at \qtyrange{18}{61}{\percent}.
For the published NVIDIA baseline, Nsight Compute shows the \xcompact{} FP32 solve moving 23.3 bytes per point, 2.9 times the compulsory 8, at \qty{1.3}{\tera\byte\per\second} (\qty{27}{\percent} of peak).

Narrower data types matter on NVIDIA, where the published baselines run in FP32 and the TC path in FP16.
The $7.2\sx$ FP16 speedup over \xcompact{} on H200 at $N=1024$ is the product of $2.0\sx$ from data width, $2.9\sx$ from \xcompact{}'s excess traffic, and $1.24\sx$ from bandwidth efficiency (the GEMM, compute-bound at this size, moves the compulsory 4 bytes per point at \qty{1.6}{\tera\byte\per\second}).
Only the $2.0\sx$ from data width can be separated from the remaining $6.1\sx$ on B200, where we did not profile \xcompact{}.
The AMD baseline already stores FP16 and gains nothing from data width.

The same accounting gives the grid size above which an ideal Thomas solver, one that moves only the compulsory traffic at full memory bandwidth, would be faster.
A GEMM running at its dense compute peak $\Pi_\text{TC}$ takes $2N^4/\Pi_\text{TC}$, while a Thomas solver saturating memory bandwidth $B_\text{mem}$ at the same data width takes $V_\text{min}/B_\text{mem}$.
The two are equal at
\begin{equation}
  N^\ast = \frac{\Pi_\text{TC}\,(s_\text{in}+s_\text{out})}{2B_\text{mem}},
  \label{eq:nstar}
\end{equation}
which for FP16 is roughly $410$ on H200, $560$ on B200, $370$ on MI300A, and $580$ on MI350X.
$N^\ast$ scales with the rate at which the GEMM runs, which in FP16 is \qty{84}{\percent} of peak on H200 and B200 and \qtyrange{45}{50}{\percent} on MI300A and MI350X (\cref{sec:roofline-cmp}).
The crossover for these rates lies near $0.84N^\ast$ on NVIDIA and $0.5N^\ast$ on AMD.
Above it, the GEMM is faster only while banded solvers run at less than ${\sim}N^\ast/N$ of peak bandwidth.
For $N=1024$, an FP16 Thomas solve at full H200 bandwidth would take \qty{0.89}{\milli\second}, a third of the GEMM time.

\section{Performance results}
\label{sec:results}

The main results of this section and of \cref{sec:e2e} are as follows.
For $N=1024$, the FP16 GEMM solves a line system $7.2\sx$ faster than the published \xcompact{} solver on H200 and $12.2\sx$ faster on B200 (\cref{tab:headline}).
This GEMM is also $4.8\sx$, $4.3\sx$, and $3.4\sx$ faster than the vendor solver on H200, MI350X, and MI300A, respectively (\cref{tab:vendor}).
A complete right-hand side with FP16 GEMMs and FP32 state is $7.9\sx$, $15.4\sx$, $2.6\sx$, and $4.5\sx$ faster than a Thomas-based right-hand side on H200, B200, MI350X, and MI300A, respectively (\cref{tab:e2e}).
The H200 solves of this right-hand side are $5.5\sx$ faster, and its other kernels account for the rest of the speedup (\cref{tab:rhs_breakdown}).
FP16 and TF32 GEMMs with FP32 state match FP32 to within \qty{0.07}{\percent} in kinetic energy and \qty{0.11}{\percent} in dissipation for the Taylor--Green vortex from Mach $0.1$ to $1.25$ when the solution filter runs in FP32 (\cref{tab:tgv_mach}).
A complete H200 time step with that filter is $2.4\sx$ faster than a Thomas step at $N=512$ and $1.7\sx$ faster at $N=1024$ (\cref{tab:validated}).
An ideal Thomas solver would be faster than the GEMM above $N^\ast = 370$--$580$ (\cref{eq:nstar}).

Kernel-level $\Tinv$ GEMM performance isolates the solve from the rest of the right-hand side.
It does not bound the end-to-end speedups of \cref{sec:e2e}, which also gain from fusing the state update into the GEMM and from a single-pass flux kernel.
We report it per variable, sweep direction, and linear solve at the largest grid size for which baselines are available.
\Cref{sec:results_solve} covers NVIDIA H200 and B200 against \xcompact{} DistD2-TDS and \compack{} PCR baselines; \cref{sec:amd} follows the comparison on AMD MI300A and MI350X using a hand-written HIP Thomas kernel baseline; \cref{sec:roofline-cmp} collects a cross-platform performance summary and discussion.

\subsection{NVIDIA H200 and B200}
\label{sec:results_solve}

\begin{table}[tbph]
  \centering 
  \caption{
    Compact-FD solve time per variable per sweep direction on NVIDIA H200 and B200 ($N=1024$).
    Derivative-only TC rows time a $5 \times 1024^2$ batch and divide by five; fused rows time a single-variable $1024^2$ batch.
    $^\ddagger$\xcompact{} with the \texttt{compact10\_penta} extension (\cref{sec:equations}).
    \xcompact{} derivative-and-filter rows are twice the measured derivative-only time (two Thomas solves).
    $^\dagger$This work.
  } 
  \label{tab:headline}
  \begin{tabular}{ll rr r}
    \toprule
    Method & Prec. & H200 (ms) & B200 (ms) & B200/H200 \\
    \midrule
    \multicolumn{5}{l}{\textit{Tridiagonal, 6th-order, derivative only (1 solve)}} \\
    TC$^\dagger$ & FP8\phantom{2} & \num{1.76} & \num{0.66} & $2.67\sx$ \\
    TC$^\dagger$ & FP16 & \num{2.66} & \num{1.16} & $2.29\sx$ \\
    TC$^\dagger$ & TF32 & \num{5.61} & \num{2.61} & $2.15\sx$ \\
    \xcompact{} & FP32 & \num{19.04} & \num{14.13} & $1.35\sx$ \\
    \xcompact{} & FP64 & \num{24.92} & \num{19.19} & $1.30\sx$ \\
    \midrule
    \multicolumn{5}{l}{\textit{Tridiagonal, 6th-order, derivative \& Pad\'e filter}} \\
    TC (fused)$^\dagger$ & FP8\phantom{2} & \num{1.84} & \num{1.72} & $1.07\sx$ \\
    TC (fused)$^\dagger$ & FP16 & \num{2.81} & \num{2.00} & $1.40\sx$ \\
    TC (fused)$^\dagger$ & TF32 & \num{6.71} & \num{3.17} & $2.12\sx$ \\
    \xcompact{}  & FP32 & \num{38.08} & \num{28.26} & $1.35\sx$ \\
    \xcompact{}  & FP64 & \num{49.84} & \num{38.38} & $1.30\sx$ \\
    \midrule
    \multicolumn{5}{l}{\textit{Pentadiagonal, 10th-order}} \\
    TC$^\dagger$    & FP16 & \num{2.66} & \num{1.16} & $2.29\sx$ \\
    TC$^\dagger$    & TF32 & \num{5.61} & \num{2.61} & $2.15\sx$ \\
    x3d2$^\ddagger$ & FP32 & \num{16.84} & \num{13.59} & $1.24\sx$ \\
    x3d2$^\ddagger$ & FP64 & \num{21.16} & \num{14.95} & $1.41\sx$ \\
    \compack{} & FP32 & \num{65.35} & \num{71.7} & $0.91\sx$ \\
    \compack{} & FP64 & \num{88.05} & \num{97.07} & $0.91\sx$ \\
    \bottomrule
  \end{tabular}
\end{table}

\Cref{tab:headline} reports per-variable, per-direction compact-FD solve times on H200 and B200 across the three operators we focus on: 6th-order with and without a Pad\'e filter, and 10th-order.
The Pad\'e filter case requires two solves for the baselines and the pentadiagonal 10th-order accurate case has a larger band.

For H200-to-B200 comparison we use TF32 for the TC path and FP32 for the Thomas and PCR baselines.
TF32 is chosen because both operands enter as FP32, which makes it the closest input-format comparison that still uses the tensor cores (accuracy in \cref{sec:precision}).
Without tensor cores, an FP32 GEMM at $N=1024$ takes \qty{42.31}{\milli\second} on H200 and \qty{33.85}{\milli\second} on B200 (\cref{tab:precision_recovery}), compared with \qty{19.04}{\milli\second} and \qty{14.13}{\milli\second} for \xcompact{}.
The speedup comes from the tensor-core precision tiers.

Against \xcompact{} DistD2-TDS FP32 for $N=1024$, TC TF32 is $3.4\sx$ faster and FP16 $7.2\sx$ on H200; on B200 the speedups are more pronounced at $5.4\sx$ and $12.2\sx$.

The B200 FP8 speedup of $21.4\sx$ is a capability measurement, not a production configuration.
The forward-error bound for 3-bit FP8 mantissas is $O(1)$ (\cref{sec:precision}).
Fusing replaces the two Thomas solves of the baseline with one GEMM and raises the speedup over \xcompact{} by $1.7$--$1.9\sx$ on H200 and $1.65\sx$ for TF32 on B200.
In FP16 and FP8 on B200 the fused-update traffic (\cref{sec:fused_filter}) limits the gain to $1.16\sx$ and $0.77\sx$.

\begin{figure}[H]
  \centering
  \includegraphics{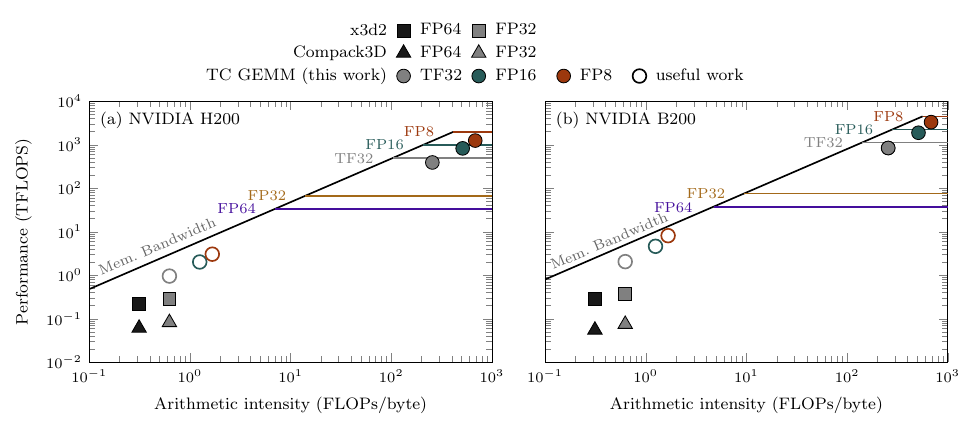}
  \caption{NVIDIA (a) H200 and (b) B200 GPU rooflines.
    x3d2 (6th-order tridiagonal) and Compack3D (10th-order pentadiagonal) baselines are shown at FP32 and FP64 computation precisions.
    Filled circles plot the TC GEMMs (TF32, FP16, FP8) at their hardware FLOP rate and arithmetic intensity.
    Tridiagonal and pentadiagonal operators give the same $N\times N$ GEMM (\cref{sec:equations}), so one point represents both.
   Hollow markers plot the GEMMs at their useful-work rate $W_\text{Thomas}/t$ and useful arithmetic intensity $W_\text{Thomas}/V_\text{min}$ (\cref{sec:datavolume}).}
  \label{fig:roofline_nvidia}
\end{figure}

\Cref{fig:roofline_nvidia} shows the TC GEMMs at \qtyrange{74}{84}{\percent} of the dense tensor-core peak (filled markers), except FP8 on H200 at \qty{63}{\percent}.
The same GEMMs at their useful-work rate (hollow markers) lie below the bandwidth roof, as do Thomas and PCR.
The $2.27\sx$ higher compute ceiling on B200 (FP16 TC peak: \qty{2250}{\tflops} vs.\ \qty{989}{\tflops} on H200) is the main cause of its performance advantage, since TC GEMM scales with this ceiling and the bandwidth-bound solvers do not.
Across all precision/fused combinations in \cref{tab:headline}, TC GEMM is $1.07$--$2.67\sx$ faster on B200 than H200: the lower end ($1.07\sx$) corresponds to the fused FP8 path where the filter GEMM approaches its bandwidth limit, and the upper end ($2.67\sx$) to the bare FP8 derivative-only kernel.
\xcompact{} gains only $1.24$--$1.41\sx$, less than B200's $1.67\sx$ bandwidth advantage, as expected for a kernel that runs well below the bandwidth limit (\cref{sec:datavolume}).
\compack{}'s distributed PCR regresses to $0.91\sx$, which we attribute to the latency of its global barriers within each line (\cref{sec:structural_advantages}).

\begin{figure}[tbph]
  \centering
  \includegraphics{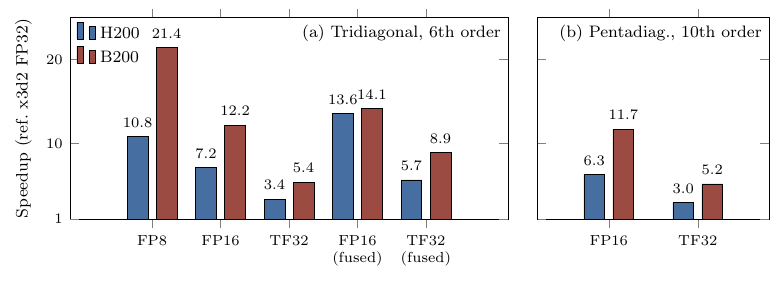}
  \caption{Speedup of TC GEMM variants over the \xcompact{} FP32 Thomas baseline for $N = 1024$ and (a)~6th order accurate tridiagonal and (b)~10th order accurate pentadiagonal solves on NVIDIA H200 and B200 as labeled.
  Bracketed variants use the fused derivative-and-filter operator $\bM_f$ (\cref{sec:fused_filter}).
 }
  \label{fig:speedup_nvidia}
\end{figure}

\Cref{fig:speedup_nvidia} shows the speedup trends.
The fused-filter variants have speedups of $13.6\sx$ on H200 and $14.1\sx$ on B200 for FP16 compute.
The B200 FP8 speedup is $1.76\sx$ the FP16 speedup, below the $2\sx$ ratio of their peaks.
Pentadiagonal speedups are shown only for the derivative-only path.
A fused pentadiagonal path, whose GEMM has the same shape as the tridiagonal one, was not timed.

\subsection{AMD MI300A and MI350X}
\label{sec:amd}

Our reformulation extends naturally to AMD hardware, for which AMD uses the terminology matrix core instead of tensor core.
We first use the AMD MI300A (\qty{128}{\giga\byte} unified HBM3, \qty{5.3}{\tera\byte\per\second}, \qty{980.6}{\tflops} dense FP16 via MFMA~\cite{amd_mi300a_ds}), the accelerator in Lawrence Livermore National Laboratory's El~Capitan, with hipBLASLt in place of cuBLAS.
The Thomas baseline is a coalesced HIP kernel described below.

We benchmark three grid sizes: $N=256$ ($\mathrm{batch}=5\times256^2=328\text{K}$ systems), $N=512$ ($\mathrm{batch}=5\times512^2=1.31\text{M}$), and $N=1024$ ($\mathrm{batch}=5\times1024^2=5.24\text{M}$), corresponding to one pencil direction for a $256^3$, $512^3$, or $1024^3$ grid with 5 variables.
Here, we focus on the 6th-order tridiagonal scheme for clarity.

We implement a Thomas baseline for benchmarking: a HIP kernel that solves the periodic tridiagonal system with the rank-1 Sherman--Morrison correction~\cite{golub2013}, and a non-periodic variant without it.
Both transpose the data so that memory access is coalesced (\cref{sec:datavolume}).
Neither \xcompact{} nor \compack{} supports HIP/ROCm, and no production compact-FD baseline was available on the latest AMD~GPU platforms at the time of writing.
For $N=512$, the periodic HIP Thomas kernel (\qty{10.5}{\milli\second}) is within \qty{5}{\percent} of rocSPARSE's FP32 solver (\qty{10.0}{\milli\second}) on MI300A.
Therefore, the hand-written and optimized HIP kernel serves as the primary comparison for this work on AMD devices.
rocSPARSE on MI350X is faster than this kernel at $N=256$ and $512$ and within \qty{6}{\percent} of it at $N=1024$ (\cref{sec:vendor}).
For $N=1024$, this kernel moves the compulsory traffic at \qty{5}{\percent} of MI300A's peak HBM bandwidth (\cref{tab:datavolume}).

\begin{table}[tbph]
  \caption{
    Thomas algorithm against a $\Tinv$ GEMM on AMD MI300A and MI350X for the 6th order tridiagonal scheme.
    Shown are absolute time (ms) and speedup for one pencil direction with 5 flow variables.
    Batches: $328\text{K}$, $1.31\text{M}$, $5.24\text{M}$ for $N=\{256,512,1024\}$.
    Speedups are relative to the faster of the periodic and non-periodic Thomas kernels at each $N$.
  }
  \label{tab:amd}
  \centering
  \setlength{\tabcolsep}{3pt}
  \begin{subtable}{0.4\linewidth}
    \centering
    \caption{AMD MI300A}
    \begin{tabular}{lrrr}
      \toprule
      & $N=256$ & $512$ & $1024$ \\
      \midrule
      \multicolumn{4}{l}{\textit{Baseline} (ms)} \\
      HIP Thomas, periodic     & 1.27 & 10.5 & 84.5 \\
      HIP Thomas, non-periodic & 1.41 & 9.01 & 74.1 \\
      HIP Thomas, best variant & 1.27 & 9.01 & 74.1 \\
      \midrule
      \multicolumn{4}{l}{\textit{This work} (ms)} \\
      hipBLASLt FP8  & 0.116 & 1.31 & 15.6 \\
      hipBLASLt FP16 & 0.145 & 1.74 & 22.6 \\
      \midrule
      \multicolumn{4}{l}{\textit{Speedup over best Thomas variant}} \\
      hipBLASLt FP8  & $10.9\sx$ & $6.9\sx$ & $4.8\sx$ \\
      hipBLASLt FP16 & $8.8\sx$ & $5.2\sx$ & $3.3\sx$ \\
      \bottomrule
    \end{tabular}
  \end{subtable}%
  \begin{subtable}{0.4\linewidth}
    \centering
    \caption{AMD MI350X}
    \begin{tabular}{lrrr}
      \toprule
      & $N=256$ & $512$ & $1024$ \\
      \midrule
      \multicolumn{4}{l}{\textit{Baseline} (ms)} \\
      HIP Thomas, periodic     & 1.152 & 6.590 & 54.46 \\
      HIP Thomas, non-periodic & 1.190 & 5.853 & 47.87 \\
      HIP Thomas, best variant & 1.152 & 5.853 & 47.87 \\
      \midrule
      \multicolumn{4}{l}{\textit{This work} (ms)} \\
      hipBLASLt FP8 OCP & 0.070 & 0.712 & 8.112 \\
      hipBLASLt FP16    & 0.088 & 0.913 & 10.54 \\
      \midrule
      \multicolumn{4}{l}{\textit{Speedup over best Thomas variant}} \\
      hipBLASLt FP8 OCP & $16.5\sx$ & $8.2\sx$ & $5.9\sx$ \\
      hipBLASLt FP16    & $13.1\sx$ & $6.4\sx$ & $4.5\sx$ \\
      \bottomrule
    \end{tabular}
  \end{subtable}
\end{table}

\Cref{tab:amd} summarizes timings and speedups at all three grid sizes.
TC GEMM via the vendor-provided hipBLASLt is faster than the coalesced Thomas baseline at every $N$ tested, by $4.8$--$10.9\sx$ for FP8 and $3.3$--$8.8\sx$ for FP16.
The margin shrinks at large $N$ because the GEMM's work per grid point grows linearly with $N$ (\cref{eq:flops-gemm}) while the Thomas time per point stays nearly constant from $N=512$ to $1024$.

We repeat the comparison on AMD MI350X (\qty{288}{\giga\byte} HBM3E, \qty{8}{\tera\byte\per\second}, \qty{2309.6}{\tflops} dense FP16 and \qty{4614}{\tflops} dense FP8 via MFMA~\cite{amd_mi350x_ds}), a successor to the MI300A.
The benchmark protocol matches the MI300A panel of \cref{tab:amd}.
Two architecture-specific points govern the MI350X rows.
OCP E4M3 is the MI350X-native FP8 format and is supported by hipBLASLt under ROCm~7.2.0; the FNUZ format used on MI300A has no valid hipBLASLt algorithm candidates, so it was omitted.
MI350X has no TF32 tier and runs FP32 GEMMs on its vector units, so its panel has no TF32 or FP32 rows.
We report FP16 as the AMD tier on MI300A as well, although MI300A offers a TF32-class format, XF32, as a rocBLAS math mode that hipBLASLt does not expose.
Through rocBLAS the $x$-direction solve at $N=512$ takes \qty{3.5}{\milli\second} with XF32, \qty{7.9}{\milli\second} with FP32 GEMMs, and \qty{3.0}{\milli\second} with FP16 GEMMs.
FP16 is also the more accurate of the two reduced formats.
The relative error with respect to FP64 is \num{1.1e-3} with XF32 and \num{6.6e-4} with FP16, since rocBLAS truncates XF32 inputs to ten mantissa bits whereas FP16 conversion rounds to nearest.

FP8 runs $5.9$--$16.5\sx$ faster than the better of the two coalesced Thomas variants, and FP16 is $4.5$--$13.1\sx$ faster.
In the full right-hand side (\cref{tab:e2e}), FP8 on MI350X is marginally slower than FP16 at $N=256$ (\qty{2.41}{\milli\second} compared with \qty{2.35}{\milli\second}) and ${\sim}\qty{3}{\percent}$ faster at $N=1024$, far below the $2\sx$ peak ratio, because the HBM-bound flux kernel dominates the step.
For $N=1024$ the MI350X GEMM is $2.1\sx$ faster than on MI300A in FP16 and $1.9\sx$ in FP8, close to the $2.4\sx$ ratio of their dense FP16 peaks.
It runs at \qty{1043}{\tflops} FP16 and \qty{1366}{\tflops} FP8, compared with \qtyrange{482}{491}{\tflops} and \qtyrange{705}{755}{\tflops} on MI300A.

\begin{figure}[tbph]
  \centering
  \includegraphics{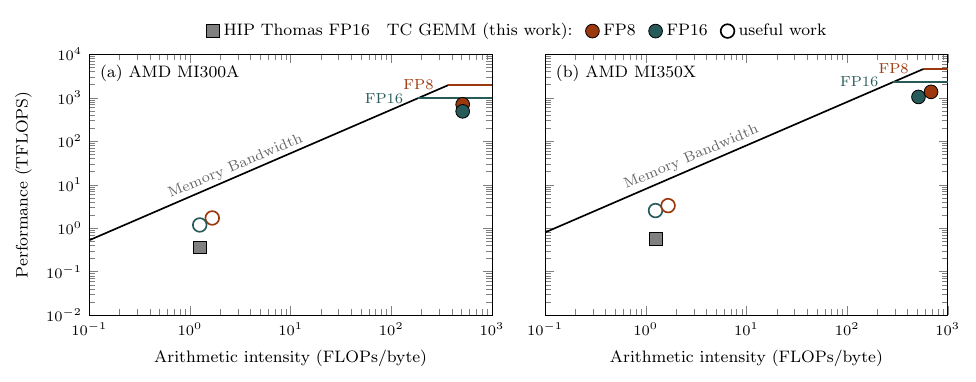}
  \caption{
    Rooflines of (a)~AMD~MI300A and (b)~MI350X at $N = 1024$.
    The HIP Thomas baseline is shown in FP16 and the matrix-core GEMMs in FP16 and FP8.
    Markers as in \cref{fig:roofline_nvidia}.
    Bandwidth roofs: \qty{5.3}{\tera\byte\per\second} HBM3 (MI300A) and \qty{8}{\tera\byte\per\second} HBM3e (MI350X).
    Ceilings are dense (no sparsity) datasheet peaks, MI300A FP16/FP8 MFMA at \qty{980.6}{}/\qty{1961.2}{\tflops}~\cite{amd_mi300a_ds} and MI350X FP16/FP8 MFMA at \qty{2309.6}{}/\qty{4614}{\tflops}~\cite{amd_mi350x_ds}.}
  \label{fig:roofline_amd}
\end{figure}

\Cref{fig:roofline_amd} places the compute kernels for $N = 1024$ on the (a)~MI300A and (b)~MI350X rooflines.
As on NVIDIA, the hollow GEMM markers lie below the bandwidth roof, and the HIP Thomas kernel lies well below it on both architectures (\cref{sec:datavolume}).
For $N=1024$ the MI350X FP8 GEMM runs at \qty{30}{\percent} of the dense FP8 peak, compared with \qtyrange{29}{39}{\percent} for large square FP8 GEMMs with random operands.

\subsection{Vendor tridiagonal solvers}
\label{sec:vendor}

cuSPARSE and rocSPARSE solve batches of tridiagonal systems in FP32 and FP64.
Neither library has an FP16 solver or a periodic solver.
We timed every such routine on the $N^2$ lines of one variable for the non-periodic sixth-order operator in FP32.
The routines are the interleaved-batch solvers with each of their algorithms, the strided-batch solvers, and the solvers of one matrix with many right-hand sides.
Every routine matches an FP64 solve to within a relative difference of $10^{-7}$, and \cref{tab:vendor} reports the fastest routine at each size.

\begin{table}[tbph]
  \centering
  \caption{
    Solve time per variable and sweep direction (ms) for the fastest vendor tridiagonal routine, our Thomas kernel, and the FP16 GEMM.
    The vendor routines are cuSPARSE \texttt{gtsvInterleavedBatch} on H200 and, on MI300A and MI350X, rocSPARSE \texttt{gtsv\_no\_pivot} at $N=256$ and $512$ and \texttt{gtsv\_interleaved\_batch} at $N=1024$.
    The last column is the speedup of the GEMM relative to the vendor routine.
  }
  \label{tab:vendor}
  \begin{tabular}{l r rrr r}
    \toprule
    GPU & $N$ & Vendor, FP32 & Thomas kernel, FP16 & GEMM, FP16 & Speedup \\
    \midrule
    H200 & 256 & 0.32 & 0.31 & 0.018 & $17\sx$ \\
    H200 & 512 & 1.87 & 2.37 & 0.18 & $10\sx$ \\
    H200 & 1024 & 13.0 & 21.7 & 2.71 & $4.8\sx$ \\
    \midrule
    MI300A & 256 & 0.14 & 0.25 & 0.029 & $4.9\sx$ \\
    MI300A & 512 & 1.21 & 1.80 & 0.35 & $3.5\sx$ \\
    MI300A & 1024 & 15.5 & 14.8 & 4.52 & $3.4\sx$ \\
    \midrule
    MI350X & 256 & 0.083 & 0.23 & 0.019 & $4.5\sx$ \\
    MI350X & 512 & 0.77 & 1.17 & 0.18 & $4.2\sx$ \\
    MI350X & 1024 & 9.02 & 9.57 & 2.10 & $4.3\sx$ \\
    \bottomrule
  \end{tabular}
\end{table}

The FP16 GEMM is $4.8\sx$ faster than cuSPARSE on H200 at $N=1024$, and it is $4.2$--$4.5\sx$ faster than rocSPARSE on MI350X and $3.4$--$4.9\sx$ faster on MI300A at every size.
Since the libraries have no FP16 solver, these ratios include the factor of two in data width.
For $N=1024$, cuSPARSE is $1.5\sx$ faster than \xcompact{} in the same precision (\cref{tab:headline}).
For the tenth-order pentadiagonal operator, the batched cuSPARSE solver takes \qty{22.2}{\milli\second} per variable at $N=1024$ on H200.
This solver is slower than \xcompact{} with our pentadiagonal extension and $8.4\sx$ slower than the FP16 GEMM.
The cost of the GEMM does not depend on the band width.
Our Thomas kernels move FP16 data and are as fast as the vendor solvers at some sizes and slower at others.
The CUDA kernel is $1.7\sx$ slower than cuSPARSE at $N=1024$, and the HIP kernel is $2.8\sx$ slower than rocSPARSE at $N=256$.

The published compact-FD codes and our right-hand-side baseline use their own solvers because the vendor routines lack several features that these codes require.
Lines can span MPI ranks, and a single-GPU library routine cannot solve such lines.
\xcompact{} sweeps each rank's part of a line locally and exchanges small reduced systems with its neighbors, whereas \compack{} factorizes the system across ranks (\cref{sec:structural_advantages}).
Some directions are periodic, and neither library has a periodic solver.
All lines share one set of coefficients, and both codes store this set once.
The batched vendor routines store a copy for each line, and the cuSPARSE routine that takes one matrix with many right-hand sides is several hundred times slower than the batched ones at these sizes.
\xcompact{} also evaluates the stencil in the same kernel as the solve.
Our Thomas kernels solve the periodic system directly, store the factors once, and move FP16 data.
Thus, a right-hand side built on cuSPARSE is $1.3$--$1.4\sx$ slower on H200 than a right-hand side built on our kernel, though cuSPARSE is faster in isolation (\cref{sec:e2e_results}).

\subsection{Cross-platform summary}
\label{sec:roofline-cmp}

\begin{table}[tbph]
  \centering
  \caption{
    Cross-vendor TC speedup over a Thomas baseline for a tridiagonal, order~6, $N=1024$, 1 variable $\times$ 1 direction kernel.
    The H/B200 baseline is \xcompact{} DistD2-TDS; MI300A and MI350X baselines are the coalesced HIP Thomas FP16 path.
    \Cref{tab:vendor} shows the vendor solvers, which are $1.5\sx$ faster than \xcompact{} on H200 and $1.06\sx$ faster than the HIP kernel on MI350X at this size.
  }
  \label{tab:cross_platform}
  \begin{tabular}{l rrr rrr}
    \toprule
    & \multicolumn{3}{c}{Absolute time (ms)} & \multicolumn{3}{c}{TC speedup vs.\ baseline} \\
    \cmidrule(lr){2-4}\cmidrule(lr){5-7}
    GPU & Baseline & TC TF32 & TC FP16 & TF32 & FP16 & FP8 \\
    \midrule
    NVIDIA H200 & 19.04 & 5.61 & 2.66 & $\phantom{0}3.4\sx$ & $\phantom{0}7.2\sx$ & $10.8\sx$ \\
    NVIDIA B200 & 14.13 & 2.61 & 1.16 & $\phantom{0}5.4\sx$ & $12.2\sx$ & $21.4\sx$ \\
    AMD MI300A & 14.82 & --- & 4.52 & --- & $\phantom{0}3.3\sx$ & $\phantom{0}4.8\sx$ \\
    AMD MI350X & 9.57 & --- & 2.11 & --- & $\phantom{0}4.5\sx$ & $\phantom{0}5.9\sx$ \\
    \bottomrule
  \end{tabular}
\end{table}

\Cref{tab:cross_platform} collects cross-platform timings and TC speedups in the $N=1024$ case.
The TC GEMM lies above the roofline ridge point on every architecture and runs at \qtyrange{30}{84}{\percent} of the respective dense tensor-core peak, while all baselines remain bandwidth-bound.
The GEMM on AMD runs at roughly half of the dense matrix-core peak (\qtyrange{49}{50}{\percent} on MI300A and \qty{45}{\percent} on MI350X for FP16), compared with \qty{84}{\percent} for FP16 on both NVIDIA GPUs.
Large square FP16 GEMMs with random operands run at a similar fraction: \qtyrange{1030}{1115}{\tflops} on MI350X with hipBLASLt (\qtyrange{45}{48}{\percent}), and ${\sim}\qty{455}{\tflops}$ on MI300A with hipBLASLt from ROCm~7.2 (\qty{46}{\percent}).
MI300A draws its \qty{550}{\watt} power limit during these GEMMs.
The same square GEMM runs at \qty{604}{\tflops} with zero operands, which need less power per operation.
The solve GEMM shows the same dependence on its data.
It runs on MI350X at \qty{832}{\tflops} with random operands of the solve shape, \qtyrange{19}{25}{\percent} below the square GEMMs, and at \qty{1043}{\tflops} with the mostly zero $\Tinv$ (\cref{sec:tinv}).
The speedup scales with the hardware's compute-to-bandwidth ratio.
B200 runs the TF32 GEMM $2.15\sx$ faster than H200 while \xcompact{} gains $1.35\sx$, so the TF32 speedup rises from $3.4\sx$ to $5.4\sx$.
MI350X raises FP16 GEMM by $2.1\sx$ over MI300A while Thomas gains $1.5\sx$.

The AMD speedups are smaller ($3.3\sx$ on MI300A, $4.5\sx$ on MI350X).
The HIP Thomas baseline already stores FP16, which removes the factor of two from data width in the NVIDIA comparisons (\cref{sec:datavolume}).
The AMD GEMMs also run at a smaller fraction of their dense peak.

\section{End-to-end compressible-DNS step}
\label{sec:e2e}

The fundamental cost unit for compressible Navier--Stokes solvers is the evaluation of the spatial semidiscretization: flux computation, six batch-GEMM solves (three inviscid, each batching 5 conserved variables; three viscous, each batching 3 velocity components), and an in-place state update.
Forward Euler incurs one such RHS per step.
An $s$-stage explicit Runge--Kutta method (for example, TVD--RK3, $s=3$) incurs $s$.
The Taylor--Green runs of \cref{sec:e2e_accuracy} also apply a Pad\'e filter to the solution after each RK3 stage, separately from the operator $\bM_f$ of \cref{sec:fused_filter}.
\Cref{sec:e2e_validated} adds its cost to that of the RHS evaluations.
Isolated-solve benchmarks are in \cref{sec:results} and multi-GPU strong scaling is in \cref{sec:multigpu}.

\subsection{Governing equations}
\label{sec:e2e_equations}

We solve the compressible Navier--Stokes equations in conservative form~\cite{pirozzoli2010},
\begin{equation}
  \frac{\partial \bU}{\partial t}
  + \frac{\partial \bF_x}{\partial x}
  + \frac{\partial \bF_y}{\partial y}
  + \frac{\partial \bF_z}{\partial z} = \ve{V}(\bU),
  \label{eq:cns}
\end{equation}
where $\bU = (\rho,\, \rho u,\, \rho v,\, \rho w,\, \rho E)^{\mathsf T}$ is the vector of five conserved variables (with $E$ the total energy per unit mass), $\bF_x$, $\bF_y$, $\bF_z$ are the inviscid flux vectors (each with five components), and $\ve{V}(\bU)$ collects the viscous terms involving second derivatives of the directional velocities $(u, v, w)$.
The system is closed by the ideal-gas equation of state $p = (\gamma-1)\rho\bigl(E - \tfrac{1}{2}(u^2+v^2+w^2)\bigr)$, where $\gamma$ is the ratio of specific heats (taken as $\gamma = 1.4$ for air throughout).
The flux vectors $\bF_x$, $\bF_y$, $\bF_z$ are distinct from the Pad\'e filter matrix $\bF$ of \cref{tab:notation}.
The viscous term in the benchmark is $\ve{V}(\bU) = (0,\ \mu\nabla^2 u,\ \mu\nabla^2 v,\ \mu\nabla^2 w,\ 0)^{\mathsf T}$ with constant viscosity $\mu$.
The momentum equations thus contain the vector Laplacian of velocity, and the energy equation has no viscous work or heat conduction.
For the nearly incompressible Taylor--Green case at $\Ma=0.1$ (\cref{sec:e2e_accuracy}) this is the dominant viscous effect.
For the higher Mach numbers of \cref{tab:tgv_mach}, the omitted viscous work and heat conduction are not small, and those runs test the effect of precision on this model problem only.
A full viscous RHS with variable viscosity and heat conduction first differentiates velocity and temperature (12 first-derivative solves) and then the combined inviscid and viscous flux (15 solves).
These 27 field solves, compared with the 24 timed here, would lengthen both the TC and the Thomas RHS by ${\sim}\qty{12}{\percent}$ without changing the speedup to first order, since each solve is one GEMM in the TC path and one Thomas call in the baseline.

\subsection{Implementation}
\label{sec:fused_deriv}

Each RHS evaluation of \cref{eq:cns} requires six dense GEMMs of the form $\bR\,\Tinv^{\mathsf T}$ given in \cref{eq:gemm}: three inviscid solves (the five conserved variables differentiated along $x$, $y$, $z$ with the 6th-order first-derivative inverse $\Tinv_1$) and three viscous solves (the three velocity components $(u,v,w)$ differentiated twice along $x$, $y$, $z$ with the 6th-order second-derivative inverse $\Tinv_2$).
Following the in-place fusion described in \cref{sec:impl}, each GEMM writes its result directly into the state tensor $\bU$ with $\alpha_g = \pm\Delta t$ for inviscid solves, $\alpha_g = \pm\mu\Delta t$ for viscous solves (with $\mu$ the dynamic viscosity), and $\beta_g = 1$, so no intermediate buffer is needed.

The six GEMMs take 18 input fields: fifteen inviscid fluxes ($\bF_x$, $\bF_y$, $\bF_z$, five components each) and the three velocity components $(u,v,w)$, which are reused across all three viscous-direction solves.
All share the primitive variables $(\rho, u, v, w, p)$, so one CUDA kernel computes all 18 output fields in a single pass over $\bU$.
The kernel reads $5N^3$ state elements (FP16 or FP32) and writes $18N^3$ flux elements.
At the FP8 tier the kernel writes FP8 directly, avoiding a separate FP16$ \to $FP8 pass that would otherwise cost ${\sim}\qty{3}{\milli\second}$ for $N=1024$ and eliminate FP8 GEMM savings.

Memory traffic in the fused-update GEMMs is dominated by the state tensor $\bU$ (the GEMM's $C/D$ operand), which is read and written for each of six GEMMs.
Storing $\bU$ in FP16 halves this traffic.
For CFL-limited time steps ($\Delta t \gtrsim 5 \times 10^{-4}$ for $N=512$), FP16 $\bU$ stays within ${\sim}\qty{0.1}{\percent}$ of an FP32 reference over the first few hundred steps but diverges over a full Taylor--Green run (\cref{tab:tgv_mach}).
Updates for smaller $\Delta t$ (for example, $10^{-4}$) can be below the FP16 ULP (unit in last place, $9.77 \times 10^{-4}$ at 1.0) and stagnate.
The CFL limit on $\Delta t$ halves with each doubling of $N$, so FP16 state storage approaches this limit as the grid is refined.

The FP8/16 path combines the dense $\Tinv$ GEMM operator, the six RHS GEMMs in FP8 E4M3, a flux kernel that writes FP8 directly, and FP16 state storage.
Each of the six GEMMs uses FP8 E4M3 for both input operands ($A$, $B$) with an FP32 accumulator and FP16 $C/D$ (the state tensor).

On NVIDIA devices, the \texttt{cublasLtMatmul} API is used instead of \texttt{cublasGemmEx}, as FP8 requires a TN layout (transposed~$A$, non-transposed~$B$) and per-operand scale descriptors.
The $x$-direction uses a single tall GEMM; $y$ and $z$ use \texttt{cublasLtMatmul} with strided-batch layout attributes to handle the batched structure without transposition.
FP8 $\bU$ would reduce traffic further, but \texttt{cublasLtMatmul} requires $\beta=0$ for FP8 output, blocking the $\beta=1$ in-place accumulation needed for the fused update.
FP16 $\bU$ is the tightest precision compatible with the fused path.
The $\Tinv$ matrices are rescaled to fit the E4M3 range $[-448, 448]$.
For $\Tinv_1$, the scale factor $s_1 = \max|\Tinv_1| / 400$ is absorbed into the GEMM's $\alpha$ parameter; $\Tinv_2$ is rescaled similarly.
No per-step rescaling is needed: $\Tinv$ is constant and, for the Taylor--Green vortex case of \cref{sec:tgv}, flux magnitudes stay in the E4M3 range throughout.
Static scaling requires calibration at higher Reynolds numbers.
Even without shocks, fully developed turbulence is intermittent, and heavy-tailed velocity-gradient PDFs can produce transient fluxes above the smooth-case worst value.
A simulation near the resolution limit would need a flux scale factor, calibrated for example against the $99.9$th-percentile fluxes of a short FP16 spin-up, or per-step dynamic rescaling.

\subsection{Accuracy}
\label{sec:e2e_accuracy}

We name each configuration by its GEMM and state precision (for example FP16/32).
Unless stated otherwise, the Pad\'e solution filter is applied in FP32 after each RK3 stage.

\subsubsection{Taylor--Green vortex}
\label{sec:tgv}

We verify that the tensor-core-accelerated solution reproduces reference Taylor--Green vortex (TGV) decay and dissipation~\cite{taylor1937,brachet1983}.
Compressible Navier--Stokes simulations are conducted at $\Rey=1600$ and $\Ma=0.1$ using 6th-order compact-FD~\cite{lele1992} in a conservative formulation~\cite{pirozzoli2010}.
This is a standard benchmark from the International Workshop on High-Order CFD Methods~\cite{debonis2013}.
The TGV initial condition, with subscript $0$ denoting the $t=0$ field, is
\begin{align}
  u_0 &= \sin x \cos y \cos z, \quad
  v_0 = -\cos x \sin y \cos z, \quad w_0 = 0,
  \notag \\
  p_0 &= \frac{1}{\gamma \Ma^2} + \frac{1}{16}
        [\cos(2x)+\cos(2y)][\cos(2z)+2], \quad \rho_0 = 1,
  \label{eq:tgv_ic}
\end{align}
on the periodic domain $[0, 2\pi]^3$.

We test three precision tiers: FP32/32, TF32/32, and FP16/32.
In each the state is FP32, and the derivative GEMMs run in IEEE FP32 without tensor cores or in TF32 or FP16 on the tensor cores.
We use TVD--RK3~\cite{shu1988} with an unsplit evaluation of the right-hand side.
At each Runge--Kutta stage, all six flux derivatives (3~inviscid and~3 viscous directions) are computed from the same stage-beginning state snapshot before any update is applied.
This avoids the energy error of sequential (Yanenko) operator splitting.
The Pad\'e solution filter uses $\alpha_f = 0.49$ and damps unresolved high-wavenumber content.
The simulation is conducted on $t \in [0,20]$, covering the kinetic-energy decay and dissipation.

\begin{figure}[tbph]
  \centering
  \includegraphics{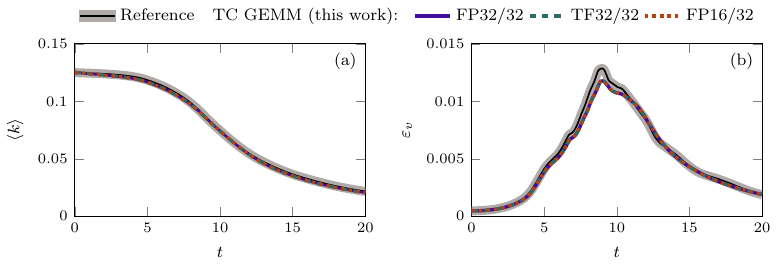}
  \caption{
    Taylor--Green Vortex validation result.
    TC compact-FD DNS ($512^3$, FP32 state, three precision tiers FP32/32, TF32/32, FP16/32) versus the dealiased pseudo-spectral $512^3$ incompressible reference of \citet{vanrees2011}.
    All three tiers produce indistinguishable results for
    (a)~averaged kinetic energy $\langle k \rangle(t)$ and
    (b)~viscous dissipation rate $\varepsilon_\nu(t)$.}
  \label{fig:tgv}
\end{figure}

\Cref{fig:tgv} shows the volume-averaged kinetic energy $\langle k \rangle(t)$ and the viscous dissipation rate $\varepsilon_\nu$.
The kinetic energy decay matches the pseudo-spectral reference closely.
The dissipation peak is within \qty{8}{\percent} in amplitude ($\varepsilon_\mathrm{peak} = 0.012$ against $0.013$) with matched peak timing ($t = 9.0$).

\begin{figure}[tbph]
  \centering
  \includegraphics{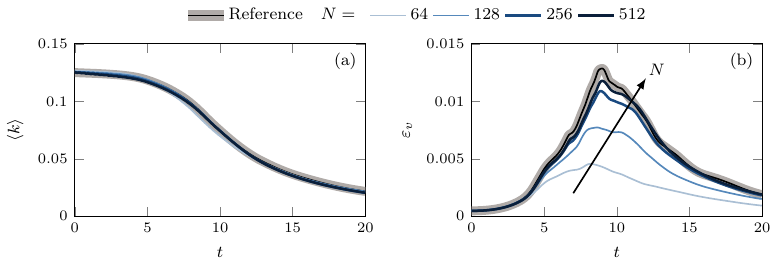}
  \caption{
    Grid-resolution sweep of the FP32/32 configuration (IEEE FP32 GEMM, no tensor cores) for the same TGV case as \cref{fig:tgv} against an incompressible pseudo-spectral baseline~\cite{vanrees2011}.
    (a)~Volume-averaged kinetic energy $\langle k \rangle(t)$.
    (b)~Viscous dissipation rate $\varepsilon_\nu(t)$. 
  }
  \label{fig:tgv_grid}
\end{figure}

\Cref{fig:tgv_grid} shows that the gap between reference and our solution is likely a discretization effect.
We sweep $N \in \{64, 128, 256, 512\}$ at FP32/32 precision: the dissipation peak rises monotonically with resolution from $0.0046$ for $N=64$ through $0.0077$ for $N=128$ and $0.0109$ for $N=256$ to $0.0118$ for $N=512$, and the peak time advances from $t=8.2$ toward the spectral $t=9.0$.
For $N=512$, TF32/32 and FP16/32 differ from the FP32/32 reference by at most \qty{0.04}{\percent} in $\langle k \rangle$ and \qty{0.08}{\percent} in $\varepsilon_\nu$ over the full simulation window (\cref{tab:tgv_mach}).

\subsubsection{Mach-number dependence}
\label{sec:mach}

The low-Mach case is expected to be the hardest for reduced-precision state storage, since the conserved energy has a background of order $1/(\gamma\Ma^2)$, so that FP16 rounding of the energy can exceed its variations.
\Cref{tab:tgv_mach} repeats the Taylor--Green run at $N=512$ for Mach numbers from $0.1$ to $1.25$.
TF32/32 and FP16/32 stay within \qty{0.07}{\percent} of FP32/32 in $\langle k\rangle$ and \qty{0.11}{\percent} in $\varepsilon_\nu$ at every Mach number run.
FP16/16 diverges at every Mach number tested ($0.5$ to $1.25$), earlier at lower Mach number, even with the energy stored as its deviation from the background value.
FP16/32 uses the same FP16 GEMMs with the state in FP32, so the divergence comes from the FP16 state.
Higher-precision derivatives do not reliably fix FP16 state storage.
In a $\Rey=400$ Taylor--Green case at Mach 1.25 ($N=256$), FP16 state with TF32 derivative GEMMs stays within \qty{0.31}{\percent} of FP32/32 in $\langle k\rangle$ and \qty{0.53}{\percent} in $\varepsilon_\nu$, or \qty{0.23}{\percent} and \qty{0.27}{\percent} with FP32 derivatives and stochastic rounding of the state.
In the $\Rey=1600$, Mach 0.1 case, which differs in both Reynolds and Mach number so that neither can be singled out as the cause, the same TF32 configuration suppresses the transition and $\varepsilon_\nu$ deviates by \qty{68}{\percent}.

\begin{table}[tbph]
  \centering
  \caption{Taylor--Green vortex ($\Rey=1600$, $N=512$, filter after each RK3 stage): maximum deviation of $\langle k\rangle$ / $\varepsilon_\nu$ from FP32/32 at the same Mach number over $t\in[0,20]$, in percent of the peak value.
  For FP16/16 the time at which the run diverged (NaN) is given.
  Dashes mark runs not performed.}
  \label{tab:tgv_mach}
  \small
  \begin{tabular}{l ccc}
    \toprule
    $\Ma$ & TF32/32 & FP16/32 & FP16/16 \\
    \midrule
    0.1 & 0.03 / 0.08 & 0.04 / 0.08 & --- \\
    0.5 & --- & 0.06 / 0.09 & diverged at $t=6.7$ \\
    0.75 & 0.07 / 0.09 & 0.07 / 0.09 & diverged at $t=9.7$ \\
    1 & 0.06 / 0.08 & 0.06 / 0.08 & diverged at $t=13.3$ \\
    1.25 & 0.05 / 0.11 & 0.05 / 0.10 & diverged at $t=16.9$ \\
    \bottomrule
  \end{tabular}
\end{table}

\subsubsection{Non-periodic boundaries and stretched grids}
\label{sec:nonperiodic_tests}

\begin{figure}[tbph]
  \centering
  \includegraphics{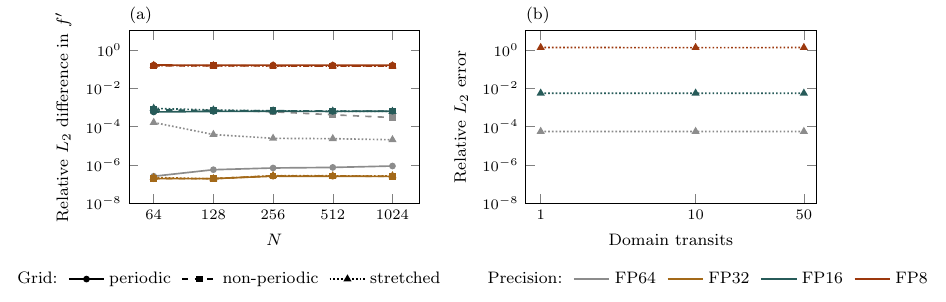}
  \caption{
    Non-periodic and stretched-grid tests.
    (a)~Error of the sixth-order first derivative of sinusoids with at least 16 grid points per wavelength, on periodic, non-periodic (Lele closures), and stretched grids.
    Colored curves show the rounding error as the relative $L_2$ difference from the FP64 result of the same discrete operator.
    Gray curves show the discretization error as the FP64 error relative to the exact derivative.
    (b)~Relative $L_2$ error with respect to the exact solution for 1D advection through inflow and outflow boundaries on the stretched grid ($N=256$, Pad\'e filter $\alpha_f=0.45$).
    TF32 coincides with FP16 in both panels and FP32 with FP64 in (b), so both are omitted.
  }
  \label{fig:nonperiodic}
\end{figure}

We test the reduced-precision operator with a non-circulant $\bT$ in one dimension.
\Cref{fig:nonperiodic} applies the sixth-order first derivative with the boundary closures of \citet{lele1992} on uniform and on stretched grids ($\tanh$ clustering toward both ends, metric applied after the GEMM).
Tensor-core rounding is emulated by rounding the operands to each format and accumulating in FP32, which matches a hipBLASLt FP16 GEMM on MI350X to \num{2.5e-4} relative.
The test functions are 64 sinusoids with random phases and wavenumbers up to $N/16$, so every wave spans at least 16 grid points.
\Cref{fig:nonperiodic}(a) separates rounding error from discretization error.
We measure the rounding error as the relative $L_2$ difference between a reduced-precision result and the FP64 result of the same discrete operator.
This error is independent of $N$ on all three grids and is \numrange{6e-4}{9e-4} for TF32 and FP16 and \numrange{2e-7}{3e-7} for FP32.
Thus, the boundary closures and the metric do not amplify the rounding error.
The discretization error is the FP64 error relative to the exact derivative.
For the periodic grid, this error increases from \num{3e-7} to \num{9e-7} as the shortest wave decreases from 21 grid points at $N=64$ to 16 grid points at $N=1024$.
The discretization error on the non-periodic grid is \numrange{3e-4}{7e-4} due to the boundary closures and is comparable to the FP16 rounding error.
The discretization error on the stretched grid decreases from \num{2e-4} to \num{2e-5}.
For a fixed wavenumber of four cycles per domain, the FP64 error decreases as $N^{-6}$ on the periodic grid and as $N^{-3.5}$ on the other two grids.
A third-order boundary closure gives the latter rate in the $L_2$ norm.
Rounding the inverse to TF32 or FP16 changes the largest real part of the semi-discrete advection operator's spectrum by ${\sim}10^{-9}$ in units of the time step on the uniform grid.
For the stretched grid, where the real part is already positive in FP64 and the Pad\'e filter stabilizes all precisions in the same way, rounding lowers it by less than $10^{-4}$.
In a 1D advection problem with inflow and outflow boundaries on the stretched grid ($N=256$, Pad\'e filter with $\alpha_f=0.45$), the TF32 and FP16 errors relative to the exact solution stay at \num{5.5e-3} over 50 domain transits without growing.
The FP32 and FP64 errors are \num{6e-5} on the same grid, so rounding of the operator sets the TF32 and FP16 level.
FP8 errors stay near $1.3$, larger than the solution itself.

\subsection{Right-hand-side performance}
\label{sec:e2e_results}

\begin{table}[tbph]
  \centering
  \caption{Per-RHS-evaluation time and speedup for $N \in \{256, 512, 1024\}$ on H200, B200, MI300A, and MI350X.
  Slash notation is \texttt{<GEMM compute>/<state storage>}.
  Speedup is relative to the non-TC Thomas baseline at each $N$.
  The Thomas baseline stores the state in FP32; its solves read and write FP16 line data and compute in FP32.
  For each $N$, the MI300A Thomas column uses the faster HIP kernel (coalesced at $N=256$ and $512$, plain at $N=1024$).
  The H200 TF32/32 case with $N=1024$ uses the cublasLt heuristic algorithm without the algorithm search used elsewhere, since the FP32 state and flux buffers occupy too much of the \qty{141}{\giga\byte} of HBM for the search; this time is therefore an upper bound.}
  \label{tab:e2e}
  \setlength{\tabcolsep}{3pt}
  \begin{subtable}{0.5\linewidth}
    \centering
    \caption{NVIDIA H200}
    \begin{tabular}{r rrrrr}
      \toprule
      & \multicolumn{1}{c}{Non-TC} & \multicolumn{4}{c}{TC GEMM} \\
      \cmidrule(lr){2-2}\cmidrule(lr){3-6}
      & Thomas & TF32/32 & FP16/32 & FP16/16 & FP8/16 \\
      $N$ & (ms) & (ms) & (ms) & (ms) & (ms) \\
      \midrule
      $256$  & 12.25  & 1.77             & 1.60   & 0.936 & 0.818 \\
      $512$  & 94.60  & 18.03            & 12.36  & 7.30  & 6.21  \\
      $1024$ & 850.59 & $233.9$          & 107.71 & 89.64 & 57.20 \\
      \midrule
      \multicolumn{6}{l}{\textit{Speedup vs.\ Thomas}} \\
      $256$  & --- & $6.9\sx$             & $7.7\sx$ & $13.1\sx$ & $15.0\sx$ \\
      $512$  & --- & $5.2\sx$             & $7.7\sx$ & $13.0\sx$ & $15.2\sx$ \\
      $1024$ & --- & $3.6\sx$             & $7.9\sx$ & $9.5\sx$ & $14.9\sx$ \\
      \bottomrule
    \end{tabular}
  \end{subtable}%
  \begin{subtable}{0.5\linewidth}
    \centering
    \caption{NVIDIA B200}
    \begin{tabular}{r rrrrr}
      \toprule
      & \multicolumn{1}{c}{Non-TC} & \multicolumn{4}{c}{TC GEMM} \\
      \cmidrule(lr){2-2}\cmidrule(lr){3-6}
      & Thomas & TF32/32 & FP16/32 & FP16/16 & FP8/16 \\
      $N$ & (ms) & (ms) & (ms) & (ms) & (ms) \\
      \midrule
      $256$  & 9.50 & 1.12 & 0.80 & 0.56 & 0.49 \\
      $512$  & 83.42 & 7.76 & 6.13 & 3.88 & 3.29 \\
      $1024$ & 843.37 & 94.29 & 54.83 & 43.57 & 26.38 \\
      \midrule
      \multicolumn{6}{l}{\textit{Speedup vs.\ Thomas}} \\
      $256$  & --- & $8.5\sx$ & $11.9\sx$ & $17.0\sx$ & $19.4\sx$ \\
      $512$  & --- & $10.7\sx$ & $13.6\sx$ & $21.5\sx$ & $25.4\sx$ \\
      $1024$ & --- & $8.9\sx$ & $15.4\sx$ & $19.4\sx$ & $32.0\sx$ \\
      \bottomrule
    \end{tabular}
  \end{subtable}

  \vspace{0.8em}

  \begin{subtable}{0.4\linewidth}
    \centering
    \caption{AMD MI300A}
    \begin{tabular}{r rrr}
      \toprule
      & \multicolumn{1}{c}{Non-TC} & \multicolumn{2}{c}{TC GEMM} \\
      \cmidrule(lr){2-2}\cmidrule(lr){3-4}
      & Thomas & FP16/32 & FP8/32 \\
      $N$ & (ms) & (ms) & (ms) \\
      \midrule
      $256$  & 12.64   & 5.82   & 7.13 \\
      $512$  & 135.52  & 48.72  & 60.83 \\
      $1024$ & 1894.46 & 421.59 & 493.42 \\
      \midrule
      \multicolumn{4}{l}{\textit{Speedup vs.\ Thomas}} \\
      $256$  & --- & $2.2\sx$ & $1.8\sx$ \\
      $512$  & --- & $2.8\sx$ & $2.2\sx$ \\
      $1024$ & --- & $4.5\sx$ & $3.8\sx$ \\
      \bottomrule
    \end{tabular}
  \end{subtable}%
  \begin{subtable}{0.4\linewidth}
    \centering
    \caption{AMD MI350X}
    \begin{tabular}{r rrr}
      \toprule
      & \multicolumn{1}{c}{Non-TC} & \multicolumn{2}{c}{TC GEMM} \\
      \cmidrule(lr){2-2}\cmidrule(lr){3-4}
      & Thomas & FP16/32 & FP8/32 \\
      $N$ & (ms) & (ms) & (ms) \\
      \midrule
      $256$  & 7.63   & 2.35   & 2.41 \\
      $512$  & 56.46  & 20.43  & 20.25 \\
      $1024$ & 489.04 & 188.30 & 181.91 \\
      \midrule
      \multicolumn{4}{l}{\textit{Speedup vs.\ Thomas}} \\
      $256$  & --- & $3.2\sx$ & $3.2\sx$ \\
      $512$  & --- & $2.8\sx$ & $2.8\sx$ \\
      $1024$ & --- & $2.6\sx$ & $2.7\sx$ \\
      \bottomrule
    \end{tabular}
  \end{subtable}
\end{table}

\Cref{tab:e2e} compares full-RHS implementations on H200, B200, MI300A, and MI350X with a non-TC Thomas baseline.
The NVIDIA paths are TF32/32, FP16/32, FP16/16, and FP8/16.
The AMD paths are FP16/32 and FP8/32 since hipBLASLt has no TF32-class tier (\cref{sec:amd}) and the AMD implementation keeps the state in FP32.
The TC FP16/16 path uses $\Tinv$ with the custom flux kernel, FP16 GEMMs, and FP16 state.
The TC FP8/16 path uses FP8 E4M3 inputs for all six RHS GEMMs, direct FP8 flux buffers, and FP16 state.
The AMD FP8/32 path uses FP8 GEMMs with FP32 state.
The GEMMs call the vendor libraries, and the Thomas solves and the NVIDIA flux kernel are hand-written CUDA and HIP kernels.
The other stencil, flux, data-layout, and state-update kernels are generated and JIT-compiled by tinygrad~\cite{tinygrad2026}.
Only TF32/32 and FP16/32 are validated by the Taylor--Green runs, and \cref{sec:e2e_validated} gives their full step cost.
The paths with FP16 state and the FP8 paths are not validated (\cref{tab:tgv_mach}).
The fused Pad\'e-filter variant is reported in \cref{tab:e2e_filter}.
All paths evaluate the same compressible Navier--Stokes RHS (6th-order compact-FD, $\Rey=1600$).

\begin{figure}[H]
  \centering
  \includegraphics{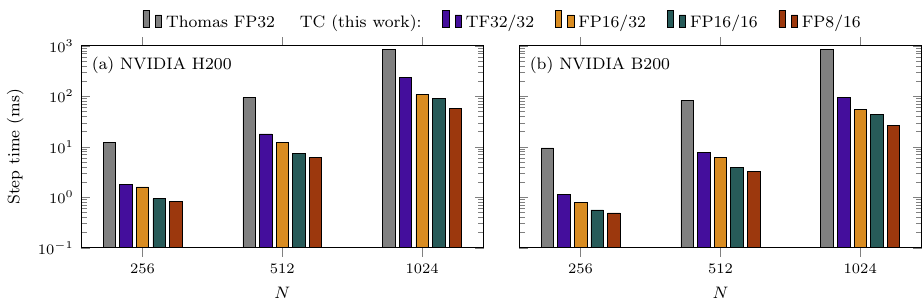}
  \caption{
    Time per RHS evaluation for $N \in \{256,512,1024\}$ on (a)~H200 and (b)~B200, without the solution filter (\cref{sec:e2e_validated}).
    Bars show the Thomas (baseline) and TC GEMM strategies for various floating-point formats.
    Slash notation: \texttt{<GEMM compute>/<state storage>}.
  }
  \label{fig:e2e_time}
\end{figure}

RHS times in \cref{tab:e2e} and \cref{fig:e2e_time} span more than an order of magnitude between non-TC Thomas and the TC FP8/16 path.
At $N=1024$ the TF32/32 and FP16/32 right-hand sides run $8.9\sx$ and $15.4\sx$ faster than Thomas on B200, and $3.6\sx$ and $7.9\sx$ on H200; FP8/16 reaches $32.0\sx$ and $14.9\sx$.
On H200, TC TF32/32 achieves $6.9\sx$ for $N=256$ but degrades to $3.6\sx$ for $N=1024$ because the cublasLt heuristic selects a suboptimal algorithm under full-FP32 memory pressure.
At matched FP16 or FP8 precision, the TC paths run $1.7$--$2.2\sx$ faster on B200 than on H200, and the Thomas baseline only $1.0$--$1.3\sx$ faster.
At FP16/32, MI350X is $2.2$--$2.5\sx$ faster than MI300A.
On MI350X the FP8/32 path adds little: the flux kernel already saturates HBM, and the FP8 GEMM is no longer on the critical path.
On MI300A the FP8/32 path is $1.2\sx$ slower than FP16/32.
FP16/32, the faster of the two validated configurations, keeps ${\sim}\qty{80}{\percent}$ of the FP16/16 speedup at $N=1024$ ($7.9\sx$ vs.\ $9.5\sx$ on H200 and $15.4\sx$ vs.\ $19.4\sx$ on B200) while storing the state in FP32.

The Thomas baseline is a CUDA kernel on NVIDIA and a HIP kernel on AMD.
It reads its right-hand side and writes its derivative in FP16, the same line-data width as the FP16 GEMM paths.
Constant-coefficient periodic tridiagonal LU factors are precomputed on the host and uploaded once as an FP32 pivot vector, and each solve runs one thread per line through forward sweep, back substitution, and the Sherman--Morrison periodic correction.
The kernel is bandwidth-limited, so FP32 or FP64 Thomas variants would increase traffic and increase the TC-GEMM speedups.
Its line solves take \qty{21.7}{\milli\second} per variable at $N=1024$ in FP16, compared with \qty{19.04}{\milli\second} for \xcompact{} in FP32 (\cref{tab:headline}).
The H200 FP16/32 speedup at $N=1024$ would be $7.3\sx$ instead of $7.9\sx$ for the solve times of \xcompact{}.
cuSPARSE is faster in isolation (\cref{tab:vendor}), but a right-hand side built on it requires a periodic correction and a conversion of the FP16 line data to FP32.
This right-hand side is $1.38\sx$ and $1.34\sx$ slower than the Thomas right-hand side at $N=256$ and $512$, respectively, and it does not fit in the \qty{141}{\giga\byte} of an H200 at $N=1024$.

\begin{figure}[tbph]
  \centering
  \includegraphics{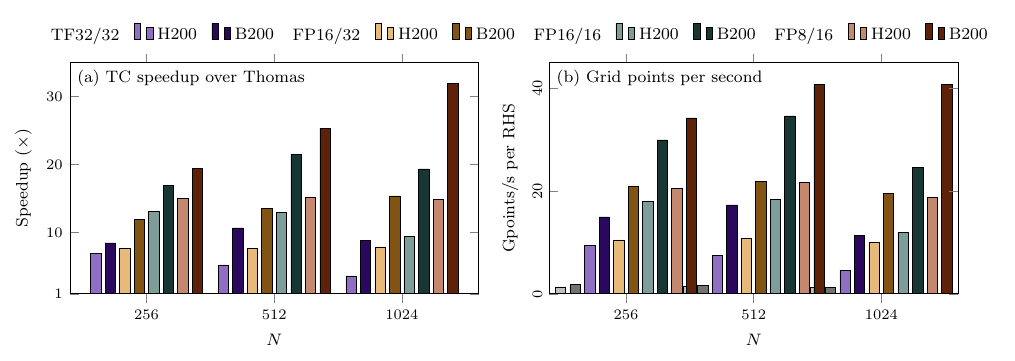}
  \caption{
    Gain of the TC GEMM paths over the non-TC Thomas baseline for $N$ as labeled.
    (a)~Speedup per RHS evaluation over Thomas for the floating-point formats and accelerators labeled.
    (b)~Grid points processed per second per RHS evaluation, for Thomas and each TC path.
    Slash notation X/Y: X is GEMM compute precision, Y is state storage precision (FP32 or FP16).
  }
  \label{fig:e2e_speedup}
\end{figure}

\Cref{fig:e2e_speedup} shows the RHS speedup over Thomas for each path.
FP16/16 is $9.5$--$13.1\sx$ faster on H200 and $17.0$--$21.5\sx$ on B200.
This gain combines three changes: replacing the Thomas solve with a $\Tinv$ GEMM on FP16 tensor cores, a flux kernel that computes all 18 flux fields in one pass over $\bU$ with the state update fused into the GEMM epilogue, and storing $\bU$ in FP16 to halve $C/D$ traffic.
\Cref{tab:rhs_breakdown} separates the solve from the other two changes on H200.
The six sweeps of one RHS were timed separately on the same right-hand-side buffers.
For $N=256$, $512$, and $1024$, these sweeps run $14.4\sx$, $12.3\sx$, and $7.5\sx$ faster with the FP16 GEMM than with the baseline's FP16 Thomas kernel, respectively.
The GEMM inside the RHS also performs the state update, and its six calls with FP32 state are $5.5$--$5.8\sx$ faster than the Thomas solves.
The time of the remaining kernels decreases by a larger factor.
The baseline spends \qtyrange{38}{40}{\percent} of its time in separate stencil, data-layout, and update kernels.
The tensor-core path replaces these kernels with one flux kernel that is $17$--$19\sx$ faster.
The solves account for \qtyrange{57}{59}{\percent} of the time the FP16/32 path saves, and the flux kernel and the fused update account for the rest.
The solves are a larger share of the time saved on MI350X.
The Thomas kernel and the transposes that coalesce its memory access take $5.2$--$9.8\sx$ longer than the GEMMs, and the solves account for \qtyrange{64}{75}{\percent} of the time saved.
The MI300A Thomas solves take $5.6$--$13.9\sx$ longer than the GEMMs, and the solves account for \qtyrange{45}{92}{\percent} of the time saved.

\begin{table}[tbph]
  \centering
  \caption{
    Time per RHS evaluation on H200, MI350X, and MI300A (ms), split into the solves and the rest, from GPU kernel traces of the timed steps.
    The solves are the six calls to the Thomas kernel or to the GEMM.
    The H200 GEMM includes the fused state update, and the AMD Thomas solves include the transposes of the coalesced kernel.
    The rest comprises the flux, stencil, data-layout, and state-update kernels and the time with no kernel running.
    The first two rows are the six sweeps timed separately on the same right-hand-side buffers.
    Totals from the traced runs are within \qty{6}{\percent} of the untraced times of \cref{tab:e2e}.
  }
  \label{tab:rhs_breakdown}
  \begin{tabular}{l rr rr rr}
    \toprule
    & \multicolumn{2}{c}{$N=256$} & \multicolumn{2}{c}{$N=512$} & \multicolumn{2}{c}{$N=1024$} \\
    \cmidrule(lr){2-3}\cmidrule(lr){4-5}\cmidrule(lr){6-7}
    & Solves & Rest & Solves & Rest & Solves & Rest \\
    \midrule
    \multicolumn{7}{l}{\textit{H200, six sweeps alone}} \\
    Thomas kernel, FP16 & 7.59 & --- & 57.1 & --- & 522 & --- \\
    GEMM, FP16 & 0.53 & --- & 4.64 & --- & 69.2 & --- \\
    \midrule
    \multicolumn{7}{l}{\textit{H200, inside the RHS}} \\
    Thomas & 7.53 & 4.64 & 57.0 & 37.2 & 534 & 324 \\
    TC FP16/32 & 1.30 & 0.28 & 10.2 & 1.99 & 97.2 & 16.7 \\
    TC FP16/16 & 0.70 & 0.23 & 5.72 & 1.61 & 80.6 & 12.9 \\
    \midrule
    \multicolumn{7}{l}{\textit{MI350X, inside the RHS}} \\
    Thomas & 4.01 & 4.08 & 31.4 & 25.9 & 265 & 231 \\
    TC FP16/32 & 0.41 & 2.05 & 3.82 & 16.7 & 50.8 & 138 \\
    \midrule
    \multicolumn{7}{l}{\textit{MI300A, inside the RHS}} \\
    Thomas & 5.66 & 6.87 & 47.2 & 86.7 & 1457 & 430 \\
    TC FP16/32 & 0.79 & 4.97 & 8.48 & 39.7 & 105 & 311 \\
    \bottomrule
  \end{tabular}
\end{table}

Switching from TC FP16/16 to TC FP8/16 adds $1.1$--$1.7\sx$ on NVIDIA.
The tensor-core peak doubles, but the memory-bound flux kernel and the FP16 $C/D$ traffic are unchanged, so the measured gain is below the $2\sx$ available in principle.

\begin{table}[tbph]
  \centering
  \caption{
    Fused derivative+filter per-RHS time (ms) and its ratio to the derivative-only time of \cref{tab:e2e} on H200 and B200 using the Padé-filtered operator $\bM_f = \bF^{-1} \bS_f \Tinv$ ($\alpha_f = 0.49$).
    Each GEMM differentiates the flux and filters the derivative in one call, at essentially the cost of the derivative-only GEMM.}
  \label{tab:e2e_filter}
  \setlength{\tabcolsep}{4pt}
  \begin{subtable}{0.35\linewidth}
    \centering
    \caption{NVIDIA H200}
    \begin{tabular}{r rr rr}
      \toprule
        & \multicolumn{2}{c}{Time (ms)} & \multicolumn{2}{c}{Ratio to deriv.\ only} \\
       \cmidrule(lr){2-3}\cmidrule(lr){4-5}
      $N$ & FP16 & FP8\phantom{2} & FP16 & FP8 \\
      \midrule
      256  & 1.01  & 0.90  & 0.98 & 0.99 \\
      512  & 7.34  & 6.22  & 0.99 & 1.00 \\
      1024 & 81.00  & 54.65  & 1.01 & 1.00 \\
      \bottomrule
    \end{tabular}
  \end{subtable}%
  \begin{subtable}{0.35\linewidth}
    \centering
    \caption{NVIDIA B200}
    \begin{tabular}{r rr rr}
      \toprule
      & \multicolumn{2}{c}{Time (ms)} & \multicolumn{2}{c}{Ratio to deriv.\ only} \\
      \cmidrule(lr){2-3}\cmidrule(lr){4-5}
      $N$ & FP16 & FP8\phantom{2} & FP16 & FP8 \\
      \midrule
      256  & 0.57  & 0.59  & 1.02 & 1.20 \\
      512  & 3.87  & 3.32  & 1.00 & 1.01 \\
      1024 & 43.03  & 26.13  & 0.99 & 0.99 \\
      \bottomrule
    \end{tabular}
  \end{subtable}
\end{table}

\Cref{tab:e2e_filter} reports one more variant, with each GEMM using $\bM_f = \bF^{-1}\bS_f\Tinv$ ($\alpha_f=0.49$), which differentiates the flux and filters the derivative in one call.
The GEMM cost is unchanged.
The filtered RHS runs in \qty{43.0}{\milli\second} (FP16) and \qty{26.1}{\milli\second} (FP8) for $N=1024$ on B200, indistinguishable from derivative-only, whereas a Thomas-based code would need a second solve per direction to filter the derivative.
Composing fixed, same-size, linear line operators into one precomputed matrix at no additional GEMM cost is a property of the matrix path that sequential Thomas solvers lack.

The $z$-direction computation runs \qty{11}{\percent} slower than $x$ for $N=1024$ on H200 because $z$ uses strided-batched GEMMs with lower occupancy than the single $(5N^2, N)\times(N, N)$ call used by $x$.
The flux kernel accounts for \qty{15}{\percent} of the step for $N=1024$ on H200 and saturates HBM, setting a floor on further gains from GEMM-precision changes alone.

\subsection{Complete time steps}
\label{sec:e2e_validated}

\Cref{tab:e2e} times only the RHS and so omits the FP32 Pad\'e solution filter, which a Thomas-based code applies as an additional Thomas solve.
A TVD--RK3 step with $n_f$ solution-filter applications costs
\begin{equation}
  t_\text{step} = 3\,t_\text{RHS} + n_f\,t_F ,
  \label{eq:step_cost}
\end{equation}
plus $k\,(t_\text{res}+t_\text{corr})$ per solve when iterative refinement is used, as in \cref{eq:ir_cost}.
Each term is measured once: $t_\text{RHS}$ in \cref{tab:e2e}, and the filter cost $t_F$ by differencing runs of the Taylor--Green driver with three, one, and no filter applications per step.
For $N=512$ on H200, these runs take 287.5, 187.5, and \qty{137.5}{\milli\second} per step, and both differences give $t_F = \qty{50.0}{\milli\second}$.
They give 705 and \qty{708}{\milli\second} for $N=1024$.
The costs add, so two measurements predict the step time for any filter schedule.
\Cref{tab:validated} combines the measured filter cost with the optimized RHS of \cref{tab:e2e}, which is faster than the driver's own RHS (\qty{45.8}{\milli\second}).

The filter itself runs in FP32.
Rounding the filter matrix $\bG = \bF^{-1}\bS_f$ to FP16 or TF32 raises its gain at the lowest wavenumbers from $1$ to $1+1.8\times10^{-4}$ for $N\ge256$.
The filter is applied nine times per step (three stages, three directions), so these modes grow by \qty{0.16}{\percent} per step, a factor of ten in ${\sim}1400$ steps.
A Taylor--Green run with the FP16-rounded filter diverged.
The forward-error bound of \cref{sec:precision} covers a single application and misses this growth.
The derivative GEMMs enter the state multiplied by $\Delta t$, and rounding them moves the semi-discrete spectrum by less than $10^{-4}$ in units of the time step (\cref{sec:e2e_accuracy}).
The filter instead multiplies the state itself, so any gain above one grows from one application to the next.
The FP32 filter is a dense GEMM on the SIMT units with cost growing as $N^4$.
One application for $N=512$ costs four times an optimized FP16/32 RHS.

With the filter applied after every stage, FP16/32 is $2.4\sx$ faster than Thomas with a Thomas filter at $N=512$ and $1.7\sx$ at $N=1024$ on H200 (\cref{tab:validated}), down from $7.7\sx$ and $7.9\sx$ for the RHS alone; TF32/32 is $2.2\sx$ and $1.5\sx$ faster.
The FP32 filter takes \qty{80}{\percent} of the FP16/32 step at $N=512$ and \qty{87}{\percent} at $N=1024$.
The Thomas filter costs 0.61 of a Thomas RHS, measured at $N=256$ and $512$ (\qty{57}{\milli\second} per application at $N=512$), close to the $15/24$ ratio of their line-solve counts.
If the Thomas filter cost nothing, FP16/32 would be $1.5\sx$ faster than Thomas at $N=512$ and $1.05\sx$ at $N=1024$.
At $N=1024$ the dense FP32 filter (\qty{705}{\milli\second}) also costs more than the Thomas filter (${\sim}\qty{520}{\milli\second}$ at the measured ratio), which reads and writes FP16 line data; an FP32 Thomas filter would move twice the data.
Filtering less often would save time but changes the solution more than the choice of GEMM precision does.
In FP32 at $N=256$, filtering once per step instead of after every stage changes the dissipation rate by up to \qty{4.8}{\percent} of its peak over $t\in[0,20]$, far more than the precision differences of \cref{tab:tgv_mach}.

\begin{table}[tbph]
  \centering
  \caption{Time per TVD--RK3 step on H200 and speedup over Thomas with the same filter schedule.
  Configuration is GEMM/state precision, and $n_f$ is the number of solution-filter applications per step.
  The Thomas baseline stores the state in FP32, as the tensor-core rows do; its RHS and filter solves read and write FP16 line data and compute in FP32.
  Accuracy is the maximum deviation from FP32/32 of $\langle k\rangle$ / $\varepsilon_\nu$, in percent of the peak value, in the Taylor--Green vortex at $N=512$ and $\Ma=0.1$ (\cref{tab:tgv_mach}).
  Step times follow \cref{eq:step_cost}, with the Thomas filter at $N=1024$ estimated from its measured ratio to a Thomas RHS.}
  \label{tab:validated}
  \setlength{\tabcolsep}{4pt}
  \begin{tabular}{l l c rr rr}
    \toprule
    & & & \multicolumn{2}{c}{$N=512$} & \multicolumn{2}{c}{$N=1024$} \\
    \cmidrule(lr){4-5}\cmidrule(lr){6-7}
    Configuration & Filter, $n_f$ & Accuracy (\%) & ms & Speedup & ms & Speedup \\
    \midrule
    Thomas (FP16 lines, FP32 state) & Thomas, 3 & baseline & 457 & $1.0$ & 4112 & $1.0$ \\
    FP16/32 & FP32, 3 & $0.04$ / $0.08$ & 187 & $2.4$ & 2439 & $1.7$ \\
    TF32/32 & FP32, 3 & $0.03$ / $0.08$ & 204 & $2.2$ & 2817 & $1.5$ \\
    \bottomrule
  \end{tabular}
\end{table}

\subsection{Multi-GPU strong scaling}
\label{sec:multigpu}

We test the AllGather scheme of \cref{sec:structural_advantages} on three architectures with multi-GPU mini-apps.
Each rank owns a $p_z \times p_y \times p_x$ block of the grid, which is a pencil when one of the counts is 1, as in most rows of \cref{tab:strong_scaling}.
An AllGather collects complete lines along the sweep direction before each GEMM, and each rank only applies the rows of $\Tinv$ for its own points.
The mini-apps time the AllGathers, the pack and unpack kernels and the six GEMM sweeps but omit the flux and stencil kernels, so their $P=1$ times differ from \cref{tab:e2e}.

\begin{table}[tbph]
  \centering
  \caption{
    Strong scaling on NVIDIA H200 SXM5, AMD MI350X, and AMD MI300A for the 6th-order tridiagonal scheme with $N = 1024$, FP16.
    For all three systems, each rank stores the $N/p_d$ rows of $\Tinv$ for its own points, where $p_d$ is the rank count along the sweep direction.
    H200: 8 GPUs/node, NVLink~4.0 NV18; cublasLt FP16 kernel, three concurrent NCCL streams.
    MI350X: 8 GPUs/node, xGMI intra-node; hipBLASLt FP16 kernel, $x/y$-axis AllGathers on independent RCCL streams.
    MI300A: 4 GCDs/node, Infinity Fabric intra-node, Slingshot inter-node; hipBLASLt FP16 kernel; partial rules mark the 1-node ($P\le 4$, RCCL over Infinity Fabric) to 2-node ($P=8$, GPU-aware Cray MPICH over Slingshot) transition.
    $\eta = t_1 / t_P$; topology column gives $p_z \times p_y \times p_x$.
  }
  \label{tab:strong_scaling}
  \setlength{\tabcolsep}{3pt}
  \begin{subtable}{0.25\linewidth}
    \centering
    \caption{NVIDIA H200 SXM5}
    \begin{tabular}{r c r l}
      \toprule
      $P$ & topo. & $t$ (ms) & $\eta$ \\
      \midrule
      1 & $1{\times}1{\times}1$ & 214  & $1.00$ \\
      2 & $1{\times}1{\times}2$ & 120  & $1.79$ \\
      4 & $1{\times}2{\times}2$ & \phantom{0}74.5 & $2.88$ \\
      8 & $2{\times}2{\times}2$ & \phantom{0}47.7 & $4.50$ \\
      \bottomrule
    \end{tabular}
  \end{subtable}%
  \begin{subtable}{0.25\linewidth}
    \centering
    \caption{AMD MI350X}
    \begin{tabular}{r c r l}
      \toprule
      $P$ & topo.  & $t$ (ms) & $\eta$ \\
      \midrule
      1 & $1{\times}1{\times}1$ & 163.5 & $1.00$ \\
      2 & $1{\times}1{\times}2$ & 178.1 & $0.92$ \\
      4 & $1{\times}2{\times}2$ & \phantom{0}98.0 & $1.67$ \\
      8 & $1{\times}2{\times}4$ & \phantom{0}56.9 & $2.87$ \\
      \bottomrule
    \end{tabular}
  \end{subtable}%
  \begin{subtable}{0.25\linewidth}
    \centering
    \caption{AMD MI300A}
    \begin{tabular}{r c r l}
      \toprule
      $P$ & topo. & $t$ (ms) & $\eta$ \\
      \midrule
      1 & $1{\times}1{\times}1$  & 270 & $1.00$ \\
      2 & $2{\times}1{\times}1$  & 229 & $1.18$ \\
      4 & $1{\times}2{\times}2$  & 126 & $2.15$ \\
      \cmidrule(lr){1-4}
      8 & $1{\times}2{\times}4$  & 119 & $2.27$ \\
      \bottomrule
    \end{tabular}
  \end{subtable}
\end{table}

\Cref{tab:strong_scaling} shows that communication limits strong scaling.
For $P=8$ and $N=1024$, where $P$ is the number of GPUs, the speedup over one GPU is $4.50\sx$ on H200 and $2.87\sx$ on MI350X.
Communication dominates because the kernels are fast: at $N=1024$ the single-GPU RHS is $9.5\sx$ faster than Thomas on H200 (FP16/16) and $2.6\sx$ on MI350X (FP16/32) (\cref{tab:e2e}).
For the slower Thomas kernels, which we did not run at scale, the same communication would take a smaller share of the step, giving a higher parallel efficiency at a longer wall time.
Once the solve runs on the tensor cores, AllGather and pack/unpack together take most of the wall time at these grid sizes.

The compute--communication break-even follows from equating the GEMM time to the communication time for one sweep direction.
In the transpose scheme, a rank with $N_\mathrm{loc}^2$ complete lines performs $2 \times 5N_\mathrm{loc}^2 \times N^2$ GEMM FLOPs and exchanges about $5 N_\mathrm{loc}^2 \times N \times 2$ bytes.
The ratio is $N$ FLOPs per byte and does not depend on $N_\mathrm{loc}$.
By setting the compute time equal to the communication time, we see
\begin{equation}
  \frac{2 \times 5 N_\mathrm{loc}^2 N^2}{\Pi_\mathrm{TC}}
  = \frac{5 N_\mathrm{loc}^2 N \cdot 2}{B_\mathrm{link}},
  \quad\Longrightarrow\quad
  N_\mathrm{break} = \frac{\Pi_\mathrm{TC}}{B_\mathrm{link}}.
  \label{eq:nbreak}
\end{equation}
For B200 ($\Pi_\mathrm{TC}=\qty{2250}{\tflops}$ FP16) and NDR InfiniBand ($B_\mathrm{link}=\qty{50}{\giga\byte\per\second}$ per rank), \cref{eq:nbreak} gives $N_\mathrm{break} \approx \num{45000}$, well above practical per-direction extents.
In the AllGather scheme each rank receives $p_d - 1$ blocks and computes only its own $N/p_d$ outputs per line, so the ratio decreases to $N/(p_d-1)$ FLOPs per byte, and $N_\mathrm{break}$ is $p_d - 1$ times larger.
A mini-app with the transpose scheme of \cref{sec:structural_advantages} (slabs, \texttt{MPI\_Alltoall}, replicated $\Tinv$) ran on one 4-GPU B200 node.
Its all-to-all runs at \qty{32}{\giga\byte\per\second} per rank, or \qty{64}{\percent} of the \qty{50}{\giga\byte\per\second} NDR line rate.
For $N=1024$ and $P=4$, the $z$ sweep and an $x$ sweep overlapped with its transposes spend \qty{92}{\percent} of wall time in communication, and four GPUs run $2.1\sx$ faster than one.
The other B200 results are single-GPU because no 8-GPU B200 node was available.

We also report results on an 8-way H200 SXM5 node with NVLink~4.0 interconnects (NV18, ${\sim}\qty{900}{\giga\byte\per\second}$ per-GPU NVLink bandwidth).
We use the same cublasLt FP16 kernel as the single-GPU study, with each rank holding only its $N/P_d$ rows of $\Tinv$.
The three axis AllGathers run concurrently on independent NCCL streams; AllGather occupies \qty{26}{\percent} of wall time, pack/unpack \qty{55}{\percent}, and GEMM \qty{20}{\percent} at $P=8$, $N=1024$.
Pack/unpack is the dominant remaining cost and the ceiling on further scaling at this grid size.

On 8 intra-node MI350X GPUs (xGMI; per-GPU AllGather \qty{125}{\giga\byte\per\second} along $p_x=4$ and \qty{54}{\giga\byte\per\second} along $p_y=2$), \cref{tab:strong_scaling} shows a slowdown at $P=2$ ($N=1024$: $178.1\,$ms vs $163.5\,$ms at $P=1$).
Going from $P=1$ to $P=2$ (topology $1{\times}1{\times}2$) introduces AllGather overhead: each rank receives $p_d - 1$ blocks, and a block at $P=2$ is twice the size of one at $P=4$.
The GEMM batch halves (saving ${\sim}\qty{80}{\milli\second}$ from the $P=1$ baseline), but the large AllGather plus pack/unpack cost exceeds that saving at this rank count.
Useful scaling begins at $P\ge 4$, where the batch reduction outweighs the communication overhead.
For $P=8$, AllGather still consumes \qty{79}{\percent} of wall time, so the same break-even argument holds on AMD hardware.
Running the $x$- and $y$-axis AllGathers concurrently on independent RCCL streams saves \qty{19}{\percent}, but the gain saturates because AllGather still dominates even after the overlap (\cref{tab:strong_scaling}).

On AMD MI300A (4 accelerators per node over Infinity Fabric, Slingshot inter-node) single-node scaling reaches $2.15\sx$ at $P=4$, $N=1024$ and extends to $2.27\sx$ at $P=8$ across two nodes when $p_z=1$ avoids the inter-node link.

\section{Limitations of present work}
\label{sec:limitations}

The dense-inverse (TC GEMM) path stores a full $N \times N$ matrix per operator ($O(N^2)$ memory, instead of $O(N)$ for banded solvers), and the $O(N^4)$ GEMM arithmetic grows faster than Thomas's $O(N^3)$.
For $N=1024$ in FP16, $\Tinv$ occupies $\qty{2}{\mega\byte}$; the two operators required for compressible NS (first and second derivative) cost $\qty{4}{\mega\byte}$ in total, negligible against the $O(N^3)$ state.
The one-time FP64 inversion of $\bT$ at startup costs $O(N^3)$ arithmetic, \qty{24}{\milli\second} on the host for $N=1024$ (\cref{sec:tinv}), and is negligible amortized over any production run.
The FLOP ratio grows as $O(N)$ (\cref{tab:flop-cost}), but in the measured range the RHS speedups show no consistent trend with $N$ (\cref{tab:e2e}).
The complete-step speedup on H200 does decrease with $N$, since the FP32 filter GEMM grows as $N^4$ (\cref{sec:e2e_validated}).
One GPU holds this compressible workload up to roughly $N=1024$.
Pencil-decomposed runs keep complete lines of length $N$ on each rank (\cref{sec:structural_advantages}), so multi-GPU runs extend to larger $N$, where the bound of \cref{eq:nstar} applies.

The $z$-direction GEMMs of the right-hand side are slower at large $N$.
For $N=1024$ in FP16/32 on H200, these GEMMs take \qtyrange{30}{40}{\percent} longer than the $x$- and $y$-direction GEMMs, compared with \qty{4}{\percent} at $N=512$.
Each column of the GEMM operand in the $z$ sweep is a plane of the grid, so the kernel accesses ${\sim}N$ streams that are megabytes apart.

Most of the dense GEMM's arithmetic multiplies entries of $\Tinv$ that round to zero in FP16 (\cref{sec:tinv}).
A block-banded GEMM or a truncated explicit stencil could remove most of the work.
We keep the dense form because one vendor call then handles every operator and boundary condition, including the fused filter, and reduced-precision tensor cores make the redundant arithmetic cheap.
A block-banded form that keeps only the blocks near the diagonal reduces the arithmetic.
However, in our tests on MI350X its narrow block GEMMs ran well below peak, and the passes that assemble neighboring blocks cost more than the arithmetic saved.
The advantage over banded solvers also depends on those solvers staying far from bandwidth saturation.
An ideal Thomas solver would be faster than a peak-rate GEMM above $N^\ast$ (\cref{eq:nstar}).
The Thomas kernels measured in \cref{sec:datavolume} are far from that limit.

Iterative refinement (\cref{sec:precision_recovery}) needs three extra FP32 buffers of the size of the stacked right-hand side ($\widetilde{\ve{d}}$, $\br$, $\ve{c}$), \qty{64}{\giga\byte} at $N=1024$ for the five-variable batch.
Together with the state and flux buffers this exceeds the memory of an H200 (\qty{141}{\giga\byte}) and of a B200 (\qty{180}{\giga\byte}) in our implementation, so the $N=1024$ refinement measurements process one variable at a time.

More broadly, the reduced-precision CFD literature reports that some operators tolerate low precision better than others: explicit FD time integration in FP16 is susceptible to dynamic-range limits, cancellation, and accumulating temporal error~\cite{siklossi2025}, and certain high-order or stiff stencils require selective higher-precision treatment~\cite{karp2025}.
Consistent with this, the present work applies the Pad\'e solution filter in FP32 even when the derivative GEMMs run at TF32 or FP16 (\cref{sec:e2e_validated}).
Similar operator-by-operator choices are likely when extending the method to stiffer or wall-bounded configurations.
The FP32 filter takes most of each complete step, yet as a dense GEMM it could use the methods that recover FP32 or higher accuracy from low-precision matrix units at close to their speed.
Operands can be split into several low-precision parts whose products are summed in higher precision~\cite{markidis2018,ootomo2022}, and error-free transformations emulate FP64 GEMMs on integer matrix units~\cite{ozaki2012,ootomo2024,uchino2025,ozaki2026}.
Writing $\bG = \bG_h + 2^{-12}\bG_l$ and the scaled perturbation $s(\bU-\bar{\bU}) = \bP_h + \bP_l$ in FP16, with $\bar{\bU}$ the domain mean of each conserved variable and $s$ a power of two, the three products $\bG_h\bP_h + \bG_h\bP_l + 2^{-12}\bG_l\bP_h$ recover FP32 accuracy.
The gain excess decreases to $5\times10^{-9}$, and on MI350X one application matches FP64 to \num{4e-7}.
The correction products on H200 must be summed outside the tensor cores, whose FP32 accumulation otherwise introduces a small systematic error that grows over many filter applications~\cite{fasi2021,ootomo2022}.
We have not timed this form, and the step times of \cref{sec:e2e_validated} use the plain FP32 filter.

The precomputed $\Tinv$ requires all $N^2$ lines in a given direction to share one LHS operator.
Line-dependent coefficients need one inverse and one GEMM per distinct line operator (\cref{tab:scope}), and time-varying operators, such as those of variable-coefficient low-Mach formulations, need a new inverse whenever the operator changes.
For slowly varying operators, a safe recomputation interval would have to be determined for each problem.
The method applies to the explicit compact-FD spatial operator only.
IMEX or fully implicit time integrators involve a different block system that $\Tinv$ does not address, although the explicitly treated derivatives in an IMEX scheme can still use the GEMM.
Three-dimensional precision validation uses the triply periodic Taylor--Green vortex at $\Rey=1600$.
Non-periodic closures and stretched grids are tested in one dimension only (\cref{fig:nonperiodic}).
No reduced-precision configuration has been tested in wall-bounded flows at high $\Rey$, with strong wall-normal stretching and intermittent near-wall gradients.
FP8 passes no accuracy test here, and in such flows its static scaling would also need recalibration.

\section{Conclusions}
\label{sec:conclusions}

We reformulate the implicit line solve of compact finite-difference schemes as a dense matrix product with a precomputed inverse $\Tinv$, and use this operator as the central object of the analysis.
For TF32, FP16, or FP8 operands, the GEMM runs on the tensor cores at \qtyrange{63}{84}{\percent} of the dense peak on NVIDIA and at \qtyrange{30}{50}{\percent} on AMD.
Its speed comes from data movement, not arithmetic.
The Thomas kernels we profiled move several times the compulsory traffic, and on NVIDIA the published baselines also use wider data types (\cref{sec:datavolume}).
Isolated compact-FD solves run up to $12\sx$ faster than published NVIDIA GPU baselines at FP16 and up to $21\sx$ at FP8 (capability measurement).
Matrix-core GEMMs on AMD MI350X with $N=1024$ are $4.5\sx$ faster than an optimized Thomas baseline at FP16 and $5.9\sx$ at FP8.
The FP16 GEMM is $4.8\sx$ faster than the FP32 vendor tridiagonal solvers on H200 and $4.3\sx$ faster on MI350X at $N=1024$.
For the Taylor--Green vortex from Mach $0.1$ to $1.25$, TF32 and FP16 GEMMs stay within \qty{0.07}{\percent} of FP32/32 in kinetic energy and \qty{0.11}{\percent} in dissipation as long as the state and the Pad\'e solution filter are kept in FP32.
Storing the state in FP16 makes the runs diverge.
Kept in FP32, the solution filter becomes the main cost of a time step.
The FP16/32 compressible Navier--Stokes RHS by itself is $7.9\sx$ (H200) to $15.4\sx$ (B200) faster than our Thomas baseline at $N=1024$, whereas a complete H200 step, with the filter on the same schedule in both codes, is $2.4\sx$ faster at $N=512$ and $1.7\sx$ at $N=1024$.
The H200 solves of this RHS are $5.5\sx$ faster than the baseline's Thomas solves, and its remaining kernels are $19\sx$ faster.
Thus, the solves account for \qty{59}{\percent} of the time saved (\cref{tab:rhs_breakdown}).
Where every solve must match FP32, iterative refinement recovers that accuracy at a cost that \cref{eq:ir_cost} predicts.
The same $N{\times}N$ operator covers tridiagonal and pentadiagonal schemes at equal GEMM cost, with non-periodic closures or on stretched grids, and can fold a filter of the derivative into the same GEMM.
Solver-side distinctions that require separate engineering in Thomas-based codes amount to regenerating the precomputed operator at startup.
The kernel extends to pencil-decomposed multi-GPU runs on H200/NVLink, MI300A/Slingshot, and MI350X/xGMI, where communication and pack/unpack cost bound strong scaling.

\section*{Declaration of competing interest}

The author declares that they have no known competing financial interests or personal relationships that could have appeared to influence the work reported in this paper.

\section*{Statement of data availability}

The code supporting this work, including the scripts that produce every measured table and figure, is available under the MIT license at \url{https://github.com/sbryngelson/tensor-core-finite-diff}.

\section*{Acknowledgments}

The author appreciates discussions of this work with Florian~Sch\"afer (NYU~Courant).

Computational resources were made available via Tuolumne at Lawrence Livermore National Laboratory's Livermore Computing facility, the Oak Ridge Leadership Computing Facility at the Oak Ridge National Laboratory, which is supported by the Office of Science of the U.S.\ Department of Energy under Contract No.~DE-AC05-00OR22725 (allocation CFD154, PI Bryngelson), DeltaAI at the National Center for Supercomputing Applications (NCSA) through allocations PHY210084 and PHY240200 from the Advanced Cyberinfrastructure Coordination Ecosystem: Services \& Support (ACCESS) program, which is supported by National Science Foundation grants \#2138259, \#2138286, \#2138307, \#2137603, and \#2138296, Advanced Micro Devices, Inc.\ under the AMD University Program's AI \& HPC Cluster, the University of Florida's HiPerGator supercomputer, and hardware gifts from NVIDIA and AMD.

\section*{Funding}

The author acknowledges support from the U.S. Department of Defense, Office of Naval Research under grant numbers N00014-22-1-2519 and N00014-24-1-2094, the Army Research Office under grant number W911NF-23-10324, the Department of Energy under DOE~DE-NA0003525 (Sandia~National~Labs, subcontract), the Predictive Science Academic Alliance Program (PSAAP Awards DE-NA0004261, ``The Center for Information Geometric Mechanics and Optimization (CIGMO)'' and DE-NA0004263, ``Center for Multiscale Modeling of  Multiphase Combustion '') managed by the NNSA (National Nuclear Security Administration) Office of Advanced Simulation.

\appendix
\gdef\thesection{\Alph{section}}
\makeatletter
\renewcommand\@seccntformat[1]{\appendixname\ \csname the#1\endcsname.\hspace{0.5em}}
\@addtoreset{table}{section}
\makeatother
\renewcommand{\thetable}{\thesection.\arabic{table}}
\setcounter{table}{0}
\crefalias{section}{appendix}

\section{Equations solved in the benchmarks}
\label{sec:equations}

\Cref{tab:benchmark_matrix} maps each solver to its operator.
Every benchmark in this paper solves a system of the form $\bT \bff' = \br$ (or $\bT \bff'' = \br$ for second derivatives), where $\bT$ is a banded circulant or non-periodic matrix whose off-diagonals are set by the compact-scheme coefficients~\cite{lele1992}.
The three operators are given below, and a timing measurement confirms that the TC cost is operator-independent.

\begin{table}[tbph]
  \centering
  \caption{Benchmark matrix: scheme, derivative order, and band size for each solver.}
  \label{tab:benchmark_matrix}
  \begin{tabular}{llllll}
    \toprule
    Benchmark & Deriv. & Eq. & $\alpha$ & $\beta$ & Band \\
    \midrule
    TC (this work) & 1st & \cref{eq:lele6_1st} & 1/3 & 0 & tri \\
    HIP Thomas (AMD baseline) & 1st & \cref{eq:lele6_1st} & 1/3 & 0 & tri \\
    \xcompact{} DistD2-TDS & 2nd & \cref{eq:lele6_2nd} & 2/11 & 0 & tri \\
    TC (this work) & 1st & \cref{eq:lele10_1st} & 1/2 & 1/20 & penta \\
    \xcompact{} \texttt{compact10\_penta} & 1st & \cref{eq:lele10_1st} & 1/2 & 1/20 & penta \\
    \compack{} & 1st & \cref{eq:lele10_1st} & 1/2 & 1/20 & penta \\
    \bottomrule
  \end{tabular}
\end{table}

The tridiagonal first-derivative operator ($\alpha = 1/3$, order~6) is used by the TC tridiagonal benchmarks:
\begin{equation}
  \frac{1}{3} f'_{i-1} + f'_i + \frac{1}{3} f'_{i+1}
  = \frac{7}{9h}(f_{i+1}-f_{i-1}) + \frac{1}{36h}(f_{i+2}-f_{i-2}).
  \label{eq:lele6_1st}
\end{equation}
The tridiagonal second-derivative operator ($\alpha = 2/11$, order~6) is
\begin{equation}
  \frac{2}{11} f''_{i-1} + f''_i + \frac{2}{11} f''_{i+1}
  = \frac{12}{11h^2}\delta^2_1 f_i + \frac{3}{44h^2}\delta^2_2 f_i,
  \label{eq:lele6_2nd}
\end{equation}
where $\delta_k f_i = f_{i+k} - f_{i-k}$ and $\delta^2_k f_i = f_{i+k} - 2f_i + f_{i-k}$, is the operator executed by the \xcompact{} DistD2-TDS benchmark.
\Cref{eq:lele6_1st,eq:lele6_2nd} differ in their coefficients and in the derivative they compute, but produce $\Tinv$ matrices of the same $N \times N$ shape, so the TC GEMM cost is identical for both.
To confirm this, the three operators benchmarked with $N=1024$ on a single H200 (order~6 first derivative, $\alpha=1/3$; order~6 second derivative, $\alpha=2/11$; and order~10 pentadiagonal first derivative, $\alpha=1/2$, $\beta=1/20$) all yield identical times to four significant figures: \qty{2.660}{\milli\second} at TC FP16, and \qty{6.166}{\milli\second} at TC TF32.
The three $\Tinv$ matrices differ in value (maximum entry difference: 0.31 between the two tridiagonal operators, 1.19 between the tridiagonal and pentadiagonal).
The GEMM times match because cuBLAS selects a kernel based solely on the matrix shape.
The headline speedup numbers therefore hold for the exact operator used in the x3d2 benchmark (\cref{eq:lele6_2nd}, $\alpha=2/11$).
TC TF32 at \qty{5.61}{\milli\second} versus x3d2 FP32 at \qty{19.04}{\milli\second} gives $3.4\sx$.

The order~10 first-derivative operator ($\alpha = 1/2$, $\beta = 1/20$),
\begin{equation}
  \frac{1}{20}f'_{i-2} + \frac{1}{2}f'_{i-1} + f'_i + \frac{1}{2}f'_{i+1} + \frac{1}{20}f'_{i+2}
  = \frac{17}{24h}\delta_1 f_i + \frac{101}{600h}\delta_2 f_i + \frac{1}{600h}\delta_3 f_i,
  \label{eq:lele10_1st}
\end{equation}
is used by the TC pentadiagonal benchmarks, the x3d2 \texttt{compact10\_penta} extension, and \compack{}.
The coefficients of \cref{eq:lele10_1st} match the \compack{} benchmark exactly, so all three pentadiagonal solvers solve the same equation at the same $N=1024$.

\section{Advection-dominated precision study: the isentropic vortex}
\label{sec:vortex_precision}

This appendix measures the error of the full RK3 solution relative to the exact solution, whereas \cref{sec:e2e_accuracy} reports deviations from an FP32 run.
It separates two design axes: GEMM precision (the arithmetic of the $\Tinv$ solve) and state-storage precision (the data type of the conserved variables $\bU$ between steps).

The 2D isentropic vortex~\cite{shu1997} embedded in a 3D periodic box $[0, L]^3$ with $L=10$ is an exact traveling-wave solution of the inviscid Euler equations: $\bU(\ve{x},t) = \bU(\ve{x} - \ve{u}_\infty t,0)$.
The base flow has freestream density $\rho_\infty = 1$ and freestream pressure $p_\infty = 1/(\gamma\,\mathrm{Ma}^2)$ with $\mathrm{Ma}=0.5$, and a superimposed vortex of strength $\beta_v = 5$ centered at $(L/2,L/2)$.
Here, $\beta_v$ is the standard isentropic-vortex amplitude of~\citet{shu1997} and is distinct from the pentadiagonal compact-scheme coefficient $\beta$ of \cref{tab:notation}.
Background advection is diagonal, $\ve{u}_\infty = (1,1,1)/\sqrt{3}$, which exercises all three compact-FD solves simultaneously.
Time integration uses TVD-RK3 (Shu--Osher)~\cite{shu1988}.
The derivatives use the fused Pad\'e-filtered operator $\bM_f$ of \cref{eq:fused_matrix}, built on the 6th-order compact first derivative of \cref{eq:lele6_1st} with filter coefficient $\alpha_f=0.45$.
A Pad\'e filter with $\alpha_f=0.45$ is also applied to the solution after every time step, in the precision of the state.
Without it, every configuration, FP64 included, diverges within one period.
We use $N=128$ and $\Delta t = 0.0065$, a CFL number of roughly $0.25$ based on the maximum wave speed $|\ve{u}_\infty| + c_\infty$.
Doubling $\Delta t$ does not change the five-period errors of the FP64 and FP32-state configurations.

\begin{table}[tbph]
  \centering
  \caption{
    Relative $L_2$ error of the density against the exact solution, $\|\rho-\rho_\text{exact}\|/\|\rho_\text{exact}\|$, after the given number of periods of diagonal advection ($N=128$).
    Configuration is GEMM/state precision, and FP64 uses FP64 throughout.
  }
  \label{tab:vortex_accuracy}
  \setlength{\tabcolsep}{4pt}
  \begin{tabular}{r cccccc}
    \toprule
    Periods & FP64 & FP32/32 & TF32/32 & FP16/32 & FP16/16 & FP8/16 \\
    \midrule
1 & \num{2.7e-4} & \num{1.3e-4} & \num{2.9e-4} & \num{2.9e-4} & 0.6 & 1.6 \\
2 & \num{2.7e-4} & \num{2.4e-4} & \num{2.3e-3} & \num{2.1e-3} & 1.9 & 5.9 \\
5 & \num{8.2e-4} & \num{2.2e-2} & \num{2.1e-2} & \num{2.1e-2} & $>10$ & diverged \\
10 & \num{2.4e-2} & \num{2.4e-2} & \num{2.4e-2} & \num{2.5e-2} & $>10$ & diverged \\
    \bottomrule
  \end{tabular}
\end{table}

The TF32 and FP16 GEMMs with FP32 state stay within a factor of ten of the FP64 error for two periods (\cref{tab:vortex_accuracy}), and FP32 GEMMs match FP64.
After that, the error of every configuration increases to ${\sim}\num{2e-2}$, for the FP32-state ones between two and five periods and for FP64 between five and ten.
The common plateau indicates an error mode of the discretization that grows in every precision from a seed of rounding error, so the plateau occurs sooner at lower precision.
Storing the state in FP64 while keeping FP32 GEMMs does not delay it (\num{1.8e-2} after five periods vs.\ \num{2.1e-2} with FP32 state, both at $\Delta t = 0.013$), so the GEMM precision sets the onset.
Storing the state in FP16 fails within the first period.
\Cref{tab:precision_envelope} summarizes the horizon of each configuration with its RHS speedup.

\begin{table}[tbph]
  \centering
  \caption{
    Horizon of each configuration in the isentropic-vortex study, defined as the number of periods for which the density error of \cref{tab:vortex_accuracy} stays below \num{1e-2}.
    Speedups are per RHS evaluation, without the solution filter, over the non-TC Thomas baseline with $N=1024$ on a B200 (\cref{tab:e2e}).
  }
  \label{tab:precision_envelope}
  \setlength{\tabcolsep}{4pt}
  \begin{tabular}{l c c l}
    \toprule
    Configuration & Periods & Speedup (B200) & Status \\
    \midrule
    FP8/16   & ${<}1$     & $32\sx$  & not validated \\
    FP16/16  & ${<}1$     & $19\sx$  & not validated \\
    FP16/32  & 2 to 5     & $15\sx$  & validated (\cref{sec:e2e_validated}) \\
    TF32/32  & 2 to 5     & $9\sx$   & validated (\cref{sec:e2e_validated}) \\
    FP32/32  & 2 to 5     & ---      & reference \\
    FP64     & 5 to 10    & ---      & reference \\
    \bottomrule
  \end{tabular}
\end{table}

\bibliography{references.bib}

\end{document}